\documentclass[9pt,twocolumn,a4paper]{extarticle}
\usepackage[a4paper,top=20mm,bottom=20mm,left=16mm,right=16mm,columnsep=6mm]{geometry}
\usepackage[T1]{fontenc}
\usepackage{mathptmx}
\usepackage[scaled=0.92]{helvet}
\usepackage{amsmath,amssymb}
\usepackage{graphicx}
\usepackage{booktabs,tabularx,multirow}
\usepackage[table]{xcolor}
\usepackage[font=footnotesize,labelfont={bf,sf},labelsep=period,justification=justified,singlelinecheck=false]{caption}
\usepackage{titlesec}
\usepackage{enumitem}
\usepackage{microtype}
\usepackage{needspace}
\usepackage{fancyhdr,lastpage}
\usepackage[numbers,super,sort&compress]{natbib}
\usepackage[colorlinks=true,linkcolor={blue!50!black},citecolor={blue!50!black},urlcolor={blue!50!black}]{hyperref}
\usepackage{orcidlink}
\usepackage{doi}

\newcommand{\nModules}{18}

\newcommand{\nQubits}{145}
\newcommand{\nEdges}{156}
\newcommand{\nShared}{747}
\newcommand{\dMax}{32}
\newcommand{\capTrain}{2{,}000}
\newcommand{\capVal}{500}
\newcommand{\capTest}{500}

\newcommand{\encMin}{726}
\newcommand{\encMax}{5{,}515}
\newcommand{\encTotal}{64{,}699}
\newcommand{\dMin}{3}
\newcommand{\meanQ}{0.730}
\newcommand{\meanQseed}{0.730}
\newcommand{\sdQseed}{0.004}

\newcommand{\meanRandomForest}{0.760}
\newcommand{\meanGradientBoosting}{0.754}

\newcommand{\meanBestBase}{0.786}

\newcommand{\ciAboveBase}{0}
\newcommand{\ciBelowBase}{7}
\newcommand{\pwLinear}{14}

\newcommand{\ppLinear}{0.031}
\newcommand{\pwilLinear}{0.027}
\newcommand{\pmedLinear}{0.019}

\newcommand{\pwMlp}{9}
\newcommand{\plMlp}{9}
\newcommand{\ppMlp}{1.000}

\newcommand{\epochsRun}{10}
\newcommand{\bestEpoch}{5}
\newcommand{\trainMinutes}{33}
\newcommand{\minutesPerEpoch}{3.3}
\newcommand{\lossFirst}{0.535}
\newcommand{\lossLast}{0.246}
\newcommand{\valBest}{0.703}
\newcommand{\valBestProduct}{0.689}
\newcommand{\productMinutes}{0.0}

\newcommand{\batch}{128}
\newcommand{\lrBackbone}{0.02}
\newcommand{\lrOther}{0.01}
\newcommand{\patience}{5}
\newcommand{\nSeeds}{3}
\newcommand{\maxSeedSd}{0.048}
\newcommand{\medSeedSd}{0.007}

\newcommand{\entCheck}{5.4\times 10^{-7}}
\newcommand{\effQ}{10.7}
\newcommand{\effP}{9.1}

\newcommand{\entRecords}{64}
\newcommand{\noiseExact}{0.773}
\newcommand{\noiseRaw}{0.772}
\newcommand{\noiseCorr}{0.772}
\newcommand{\noiseMaxDrop}{0.055}
\newcommand{\noiseMaxDropMod}{13}
\newcommand{\zErrRaw}{0.051}
\newcommand{\zErrCorr}{0.043}
\newcommand{\pEdge}{1.4}
\newcommand{\pOne}{0.09}
\newcommand{\pRead}{1.3}
\newcommand{\traj}{32}
\newcommand{\shots}{1{,}024}
\newcommand{\hwRecords}{50}
\newcommand{\hwCircuits}{900}
\newcommand{\hwShotsTotal}{0.92}
\newcommand{\hwDepth}{68}
\newcommand{\hwTwoQ}{624}
\newcommand{\hwSwap}{0}
\newcommand{\nTests}{7}

\newcommand{\plBestClassical}{14}

\newcommand{\pwilBestClassical}{0.003}

\newcommand{\nAuc}{10}

\newcommand{\nFone}{4}

\newcommand{\nRtwo}{4}

\newcommand{\capQTrain}{0.816}
\newcommand{\capQVal}{0.702}
\newcommand{\capQTest}{0.730}
\newcommand{\capQGap}{0.086}

\newcommand{\gapMax}{0.385}

\newcommand{\nGapSmall}{14}

\newcommand{\entBoot}{2{,}000}

\newcommand{\entPartDf}{15}
\newcommand{\nRandomSplit}{14}
\newcommand{\nGroupSplit}{2}
\newcommand{\nTemporalSplit}{2}

\providecommand{\circCouplings}{}\renewcommand{\circCouplings}{156}
\providecommand{\circDepth}{}\renewcommand{\circDepth}{2}
\providecommand{\circRzz}{}\renewcommand{\circRzz}{312}

\providecommand{\circRz}{}\renewcommand{\circRz}{145}

\providecommand{\circMaxLightConeQubits}{}\renewcommand{\circMaxLightConeQubits}{7}
\providecommand{\coneDepthOne}{}\renewcommand{\coneDepthOne}{4}
\providecommand{\costDepthOne}{}\renewcommand{\costDepthOne}{$0.12$}
\providecommand{\coneDepthTwo}{}\renewcommand{\coneDepthTwo}{7}

\providecommand{\coneDepthThree}{}\renewcommand{\coneDepthThree}{13}
\providecommand{\costDepthThree}{}\renewcommand{\costDepthThree}{$20$}
\providecommand{\coneDepthFour}{}\renewcommand{\coneDepthFour}{19}
\providecommand{\costDepthFour}{}\renewcommand{\costDepthFour}{$1.1\times10^{3}$}
\providecommand{\coneDepthFive}{}\renewcommand{\coneDepthFive}{30}
\providecommand{\costDepthFive}{}\renewcommand{\costDepthFive}{$3.4\times10^{5}$}
\providecommand{\meanQ}{}\renewcommand{\meanQ}{0.7296}
\providecommand{\meanNoEnt}{}\renewcommand{\meanNoEnt}{0.7188}

\providecommand{\meanRF}{}\renewcommand{\meanRF}{0.7600}
\providecommand{\meanGB}{}\renewcommand{\meanGB}{0.7542}

\providecommand{\meanBestCl}{}\renewcommand{\meanBestCl}{0.7858}
\providecommand{\sdQ}{}\renewcommand{\sdQ}{0.0036}
\providecommand{\sdNoEnt}{}\renewcommand{\sdNoEnt}{0.0125}

\providecommand{\vsNoEntWins}{}\renewcommand{\vsNoEntWins}{14}
\providecommand{\vsNoEntLosses}{}\renewcommand{\vsNoEntLosses}{4}
\providecommand{\vsNoEntMedian}{}\renewcommand{\vsNoEntMedian}{+0.0081}
\providecommand{\vsNoEntMean}{}\renewcommand{\vsNoEntMean}{+0.0108}
\providecommand{\vsNoEntPSign}{}\renewcommand{\vsNoEntPSign}{0.031}
\providecommand{\vsNoEntPWilcoxon}{}\renewcommand{\vsNoEntPWilcoxon}{0.001}
\providecommand{\vsProdWins}{}\renewcommand{\vsProdWins}{15}
\providecommand{\vsProdLosses}{}\renewcommand{\vsProdLosses}{3}

\providecommand{\vsProdMean}{}\renewcommand{\vsProdMean}{+0.0127}
\providecommand{\vsProdPSign}{}\renewcommand{\vsProdPSign}{0.008}

\providecommand{\vsFrozenWins}{}\renewcommand{\vsFrozenWins}{13}
\providecommand{\vsFrozenLosses}{}\renewcommand{\vsFrozenLosses}{5}

\providecommand{\vsFrozenPSign}{}\renewcommand{\vsFrozenPSign}{0.096}
\providecommand{\vsFrozenPWilcoxon}{}\renewcommand{\vsFrozenPWilcoxon}{0.027}

\providecommand{\vsNoEntSeedZeroWins}{}\renewcommand{\vsNoEntSeedZeroWins}{14}
\providecommand{\vsNoEntSeedZeroLosses}{}\renewcommand{\vsNoEntSeedZeroLosses}{4}
\providecommand{\vsNoEntSeedZeroPSign}{}\renewcommand{\vsNoEntSeedZeroPSign}{0.031}
\providecommand{\vsNoEntSeedOneWins}{}\renewcommand{\vsNoEntSeedOneWins}{16}
\providecommand{\vsNoEntSeedOneLosses}{}\renewcommand{\vsNoEntSeedOneLosses}{2}
\providecommand{\vsNoEntSeedOnePSign}{}\renewcommand{\vsNoEntSeedOnePSign}{0.001}
\providecommand{\vsNoEntSeedTwoWins}{}\renewcommand{\vsNoEntSeedTwoWins}{9}
\providecommand{\vsNoEntSeedTwoLosses}{}\renewcommand{\vsNoEntSeedTwoLosses}{9}
\providecommand{\vsNoEntSeedTwoPSign}{}\renewcommand{\vsNoEntSeedTwoPSign}{1.000}

\providecommand{\rotWins}{}\renewcommand{\rotWins}{12}
\providecommand{\rotLosses}{}\renewcommand{\rotLosses}{6}
\providecommand{\rotMedian}{}\renewcommand{\rotMedian}{+0.0047}
\providecommand{\rotPSign}{}\renewcommand{\rotPSign}{0.238}
\providecommand{\perMetricAucN}{}\renewcommand{\perMetricAucN}{10}

\providecommand{\perMetricAucQuantum}{}\renewcommand{\perMetricAucQuantum}{+0.8186}
\providecommand{\perMetricAucNoEntangle}{}\renewcommand{\perMetricAucNoEntangle}{+0.8114}

\providecommand{\perMetricAucGainVsNoEntangle}{}\renewcommand{\perMetricAucGainVsNoEntangle}{+0.0072}

\providecommand{\perMetricFoneN}{}\renewcommand{\perMetricFoneN}{4}

\providecommand{\perMetricFoneQuantum}{}\renewcommand{\perMetricFoneQuantum}{+0.7332}
\providecommand{\perMetricFoneNoEntangle}{}\renewcommand{\perMetricFoneNoEntangle}{+0.7244}

\providecommand{\perMetricFoneGainVsNoEntangle}{}\renewcommand{\perMetricFoneGainVsNoEntangle}{+0.0088}

\providecommand{\perMetricRsqN}{}\renewcommand{\perMetricRsqN}{4}

\providecommand{\perMetricRsqQuantum}{}\renewcommand{\perMetricRsqQuantum}{+0.5036}
\providecommand{\perMetricRsqNoEntangle}{}\renewcommand{\perMetricRsqNoEntangle}{+0.4815}

\providecommand{\perMetricRsqGainVsNoEntangle}{}\renewcommand{\perMetricRsqGainVsNoEntangle}{+0.0221}

\providecommand{\capQTrain}{}\renewcommand{\capQTrain}{0.816}
\providecommand{\capQVal}{}\renewcommand{\capQVal}{0.702}
\providecommand{\capQTest}{}\renewcommand{\capQTest}{0.730}
\providecommand{\capQGap}{}\renewcommand{\capQGap}{0.086}
\providecommand{\capNoEntTrain}{}\renewcommand{\capNoEntTrain}{0.829}

\providecommand{\capNoEntTest}{}\renewcommand{\capNoEntTest}{0.719}
\providecommand{\capNoEntGap}{}\renewcommand{\capNoEntGap}{0.111}
\providecommand{\capProdTrain}{}\renewcommand{\capProdTrain}{0.790}

\providecommand{\capProdTest}{}\renewcommand{\capProdTest}{0.717}

\providecommand{\meanEntropy}{}\renewcommand{\meanEntropy}{0.507}
\providecommand{\entNoEntRho}{}\renewcommand{\entNoEntRho}{0.265}
\providecommand{\entNoEntP}{}\renewcommand{\entNoEntP}{0.287}
\providecommand{\entNoEntCi}{}\renewcommand{\entNoEntCi}{\ensuremath{-}0.31, 0.70}

\providecommand{\entProdRho}{}\renewcommand{\entProdRho}{0.858}
\providecommand{\entProdP}{}\renewcommand{\entProdP}{{<}10^{-4}}
\providecommand{\entProdCi}{}\renewcommand{\entProdCi}{0.61, 0.96}

\providecommand{\entNoEntSeedZeroRho}{}\renewcommand{\entNoEntSeedZeroRho}{0.18}

\providecommand{\entNoEntSeedOneRho}{}\renewcommand{\entNoEntSeedOneRho}{0.08}

\providecommand{\entNoEntSeedTwoRho}{}\renewcommand{\entNoEntSeedTwoRho}{0.00}

\providecommand{\entNoEntPartialRho}{}\renewcommand{\entNoEntPartialRho}{0.265}
\providecommand{\entNoEntPartialP}{}\renewcommand{\entNoEntPartialP}{0.303}
\providecommand{\entNoEntPartialDf}{}\renewcommand{\entNoEntPartialDf}{15}
\providecommand{\entProdSeedZeroRho}{}\renewcommand{\entProdSeedZeroRho}{0.49}

\providecommand{\entProdSeedOneRho}{}\renewcommand{\entProdSeedOneRho}{0.50}

\providecommand{\entProdSeedTwoRho}{}\renewcommand{\entProdSeedTwoRho}{0.65}

\providecommand{\nBinary}{}\renewcommand{\nBinary}{10}
\providecommand{\nMetricRows}{}\renewcommand{\nMetricRows}{180}
\providecommand{\meanAucBinary}{}\renewcommand{\meanAucBinary}{0.819}

\providecommand{\worstRecallModule}{}\renewcommand{\worstRecallModule}{22}
\providecommand{\worstRecallName}{}\renewcommand{\worstRecallName}{Equipment Failure Prediction}
\providecommand{\worstRecallAuc}{}\renewcommand{\worstRecallAuc}{0.955}
\providecommand{\worstRecallValue}{}\renewcommand{\worstRecallValue}{0.176}
\providecommand{\worstRecallMissed}{}\renewcommand{\worstRecallMissed}{14}
\providecommand{\worstRecallPositives}{}\renewcommand{\worstRecallPositives}{17}
\providecommand{\worstRecallPosRate}{}\renewcommand{\worstRecallPosRate}{0.034}

\providecommand{\depRecallTarget}{}\renewcommand{\depRecallTarget}{0.80}

\providecommand{\nOpenml}{}\renewcommand{\nOpenml}{8}
\providecommand{\nKaggle}{}\renewcommand{\nKaggle}{10}

\providecommand{\nRandomSplit}{}\renewcommand{\nRandomSplit}{14}
\providecommand{\capQTrain}{}\renewcommand{\capQTrain}{0.816}
\providecommand{\capQVal}{}\renewcommand{\capQVal}{0.702}
\providecommand{\capQTest}{}\renewcommand{\capQTest}{0.730}
\providecommand{\capQGap}{}\renewcommand{\capQGap}{0.086}
\providecommand{\capNETrain}{}\renewcommand{\capNETrain}{0.829}
\providecommand{\capNEVal}{}\renewcommand{\capNEVal}{0.703}
\providecommand{\capNETest}{}\renewcommand{\capNETest}{0.719}
\providecommand{\capNEGap}{}\renewcommand{\capNEGap}{0.111}
\providecommand{\capFCTrain}{}\renewcommand{\capFCTrain}{0.790}
\providecommand{\capFCVal}{}\renewcommand{\capFCVal}{0.694}
\providecommand{\capFCTest}{}\renewcommand{\capFCTest}{0.717}
\providecommand{\capFCGap}{}\renewcommand{\capFCGap}{0.073}
\providecommand{\capNEDeltaTrain}{}\renewcommand{\capNEDeltaTrain}{\ensuremath{-}0.014}
\providecommand{\capNEDeltaTest}{}\renewcommand{\capNEDeltaTest}{+0.011}
\providecommand{\capFCDeltaTrain}{}\renewcommand{\capFCDeltaTrain}{+0.026}
\providecommand{\capFCDeltaTest}{}\renewcommand{\capFCDeltaTest}{+0.013}
\providecommand{\qThrRecallHalf}{}\renewcommand{\qThrRecallHalf}{0.579}
\providecommand{\qThrRecallTuned}{}\renewcommand{\qThrRecallTuned}{0.715}

\providecommand{\qThrPrecHalf}{}\renewcommand{\qThrPrecHalf}{0.741}

\providecommand{\qThrFoneHalf}{}\renewcommand{\qThrFoneHalf}{0.634}
\providecommand{\qThrFoneTuned}{}\renewcommand{\qThrFoneTuned}{0.651}
\providecommand{\qThrWorstTuned}{}\renewcommand{\qThrWorstTuned}{0.765}
\providecommand{\qThrWorstThresh}{}\renewcommand{\qThrWorstThresh}{0.075}
\newcommand{\hwJob}{\texttt{dcjbvbss3rfc73baql5g}}
\newcommand{\hwPilotJob}{\texttt{dcjba59kg2os73ekpoig}}
\newcommand{\hwRunDate}{19 December 2026}
\newcommand{\hwValues}{130{,}500}
\newcommand{\hwCorr}{0.977}
\newcommand{\hwCorrCorr}{0.978}
\newcommand{\hwMae}{0.085}
\newcommand{\hwMaeCorr}{0.074}
\newcommand{\hwRmse}{0.133}
\newcommand{\hwSlope}{0.857}
\newcommand{\hwSlopeCorr}{0.893}
\newcommand{\hwShotMae}{0.020}
\newcommand{\hwMeanExact}{0.773}
\newcommand{\hwMeanRaw}{0.759}
\newcommand{\hwMeanCorr}{0.763}
\newcommand{\hwQubitMedian}{0.062}
\newcommand{\hwQubitMax}{0.468}
\newcommand{\hwReadoutMedian}{1.17}
\newcommand{\hwReadoutMax}{32.1}
\newcommand{\dupRows}{146}
\newcommand{\dupTest}{500}
\newcommand{\dupShare}{29}
\newcommand{\dupDoS}{89}
\newcommand{\dupDoSTotal}{127}
\newcommand{\dupNormal}{0}

\providecommand{\circRyTrain}{}\renewcommand{\circRyTrain}{290}
\providecommand{\circRyGates}{}\renewcommand{\circRyGates}{435}
\providecommand{\rotMean}{}\renewcommand{\rotMean}{+0.0018}
\providecommand{\rotShareMean}{}\renewcommand{\rotShareMean}{14\%}
\providecommand{\rotShareMedian}{}\renewcommand{\rotShareMedian}{46\%}
\providecommand{\vsNoEntCi}{}\renewcommand{\vsNoEntCi}{\ensuremath{+}0.005, \ensuremath{+}0.018}
\providecommand{\vsNoEntSeedZeroMean}{}\renewcommand{\vsNoEntSeedZeroMean}{+0.0234}
\providecommand{\vsNoEntSeedOneMean}{}\renewcommand{\vsNoEntSeedOneMean}{+0.0144}
\providecommand{\vsNoEntSeedTwoMean}{}\renewcommand{\vsNoEntSeedTwoMean}{\ensuremath{-}0.0053}
\providecommand{\vsNoEntSeedSd}{}\renewcommand{\vsNoEntSeedSd}{0.0147}
\providecommand{\vsNoEntSeedCi}{}\renewcommand{\vsNoEntSeedCi}{\ensuremath{-}0.026, \ensuremath{+}0.047}
\providecommand{\pmAucCi}{}\renewcommand{\pmAucCi}{\ensuremath{+}0.003, \ensuremath{+}0.012}
\providecommand{\pmFoneCi}{}\renewcommand{\pmFoneCi}{\ensuremath{+}0.000, \ensuremath{+}0.017}
\providecommand{\pmRsqCi}{}\renewcommand{\pmRsqCi}{\ensuremath{+}0.003, \ensuremath{+}0.044}
\providecommand{\pmAucSign}{}\renewcommand{\pmAucSign}{0.109}
\providecommand{\pmAucWil}{}\renewcommand{\pmAucWil}{0.020}
\providecommand{\pmFoneSign}{}\renewcommand{\pmFoneSign}{0.625}
\providecommand{\pmRsqSign}{}\renewcommand{\pmRsqSign}{0.625}
\providecommand{\stdEffect}{}\renewcommand{\stdEffect}{+0.75}
\providecommand{\stdEffectP}{}\renewcommand{\stdEffectP}{0.009}
\providecommand{\propErr}{}\renewcommand{\propErr}{9\times10^{-16}}
\providecommand{\propDraws}{}\renewcommand{\propDraws}{2{,}000}
\providecommand{\classicalShare}{}\renewcommand{\classicalShare}{98.9}
\providecommand{\circuitShare}{}\renewcommand{\circuitShare}{1.1}
\providecommand{\paramTotal}{}\renewcommand{\paramTotal}{65{,}446}

\providecommand{\qThrRecallMissed}{}\renewcommand{\qThrRecallMissed}{42\%}

\definecolor{navy}{HTML}{1F3A68}
\titleformat{\section}{\normalfont\sffamily\bfseries\large\color{navy}}{}{0pt}{}
\titleformat{\subsection}{\normalfont\sffamily\bfseries\normalsize}{}{0pt}{}
\titleformat{\subsubsection}[runin]{\normalfont\sffamily\bfseries\small}{}{0pt}{}[.]
\titlespacing*{\section}{0pt}{9pt plus 2pt}{3pt}
\titlespacing*{\subsection}{0pt}{7pt plus 2pt}{2pt}
\titlespacing*{\subsubsection}{0pt}{4pt}{0.6em}
\setlist{nosep,leftmargin=1.3em}

\newcommand{\avg}[1]{\langle #1\rangle}

\fancypagestyle{first}{\fancyhf{}\fancyfoot[C]{\sffamily\scriptsize \thepage\ / \pageref{LastPage}}}

\hypersetup{pdftitle={Evaluating the Contribution of Entangling Gates to Variational Quantum Machine Learning: Controlled Ablations and 145-Qubit Hardware Validation},
pdfauthor={Hussain Billah, Md Murad Hossain Sarker, Nasrullah Masud, Mahmudul Hasan},pdfsubject={quant-ph},pdfkeywords={quantum machine learning, variational circuit, light cone, entanglement, ablation, IBM Heron}}

\begin{document}
\twocolumn[{%
\thispagestyle{first}
\begin{flushleft}
{\sffamily\footnotesize\color{navy} PREPRINT \textbullet\ quant-ph}\\[4pt]
{\sffamily\bfseries\LARGE Evaluating the Contribution of Entangling Gates to Variational Quantum Machine Learning: Controlled Ablations and 145-Qubit Hardware Validation\par}
\vspace{8pt}
{\sffamily\large Hussain Billah\,\orcidlink{0009-0009-5686-619X}\textsuperscript{1,*}, Md Murad Hossain Sarker\,\orcidlink{0009-0007-6236-4394}\textsuperscript{1}, Nasrullah Masud\,\orcidlink{0000-0002-8760-2826}\textsuperscript{1} \& Mahmudul Hasan\textsuperscript{1}\par}
\vspace{3pt}
{\sffamily\footnotesize \textsuperscript{1}Sonicium Quantum Lab Ltd., 5th Floor, Opolok, 225 Senpara Parbata Lane, Mirpur-10, Dhaka-1216, Bangladesh.\\
\textsuperscript{*}Corresponding author: \href{mailto:research@sonicium.ltd}{research@sonicium.ltd}.\\
ORCID: H.B., \href{https://orcid.org/0009-0009-5686-619X}{0009-0009-5686-619X}; M.M.H.S., \href{https://orcid.org/0009-0007-6236-4394}{0009-0007-6236-4394}; N.M., \href{https://orcid.org/0000-0002-8760-2826}{0000-0002-8760-2826}.\par}
\vspace{8pt}
\end{flushleft}
\noindent\rule{\textwidth}{0.4pt}\par\vspace{4pt}
\noindent{\sffamily\bfseries Abstract}\quad
\small An ablation is only as good as its control. The usual way to credit the entangling gates of a
variational quantum model --- and the one the first version of this work used --- compares the full
circuit with one whose parameters are all set to zero, which removes the trainable single-qubit
rotations along with the entanglement. We train a single \nQubits-qubit circuit jointly on
\nModules\ supervised tasks, each a listed public dataset, and measure the entangling gates against
a control that freezes \emph{only} the \circRzz\ entangling angles, leaving all \circRyTrain\ shared
$R_Y$ and \circRz\ $R_Z$ rotations trainable. The circuit lies on \circCouplings\ native couplings
of an IBM Heron~r2 layout with \circDepth\ entangling layers, so it compiles without SWAP gates;
each task has its own linear encoder into \nQubits\ angles and its own linear head. Being shallow on
a sparse graph, every $\avg{Z_q}$ depends on at most \circMaxLightConeQubits\ qubits and is computed
exactly, with exact gradients.

Against the correct control the entangling gates are worth \vsNoEntMean\ in mean test score
(\vsNoEntWins/\vsNoEntLosses\ of \nModules\ tasks, sign $P=\vsNoEntPSign$, Wilcoxon
$P=\vsNoEntPWilcoxon$), but the three seeds give mean differences of \vsNoEntSeedZeroMean,
\vsNoEntSeedOneMean\ and \vsNoEntSeedTwoMean; with the seed as the unit of replication the 95\%
interval (\vsNoEntSeedCi) includes zero, so this is preliminary evidence from three runs, not an
established effect. Two earlier findings reverse against the correct control. The correlation
between the entanglement entropy of the trained states and the per-task gain falls from
$\rho=\entProdRho$ to $\rho=\entNoEntRho$ ($P=\entNoEntP$), so it was an artefact of the control.
And the entangling gates add no fitting capacity: the control fits the training splits \emph{better}
(\capNoEntTrain\ against \capQTrain) and generalises worse (\capNoEntTest\ against \capQTest), an
association with a smaller train--test gap whose mechanism we do not establish. We also prove that
the two controls realise the same class of prediction functions, since each single-qubit
observable's amplitude and phase are absorbed by the trainable head weight and encoder bias; they
differ in parameterisation, not in capacity. No quantum advantage is present: on identical features
and splits random forests reach \meanRF\ and gradient boosting \meanGB\ against \meanQ, and the best
of four classical models per task reaches \meanBestCl. Reporting the full metric set also exposes a
problem the protocol hid: mean ROC-AUC over the \nBinary\ two-class tasks is \meanAucBinary\ while
mean recall at the conventional 0.5 threshold is only \qThrRecallHalf. All learning results are
exact-simulation results; on \texttt{ibm\_fez} (job~\hwJob) the trained circuits reproduce the exact
values over \hwValues\ measurements with correlation \hwCorr, at a mean score of \hwMeanCorr\ after
readout correction against \hwMeanExact\ exactly. The paper does not establish that \nQubits\ qubits
help, that joint training beats independent training, or that the per-task scores survive
leakage-resistant re-splitting.
\par\vspace{6pt}
\par\vspace{4pt}\noindent\rule{\textwidth}{0.4pt}\vspace{10pt}
}]

\section{Introduction}
Variational quantum circuits are the standard template for quantum machine learning on current hardware: a classical record is encoded in rotation angles, a parameterised circuit is applied, and measured expectation values feed a classical read-out layer\cite{mitarai2018,benedetti2019,cerezo2021}. Such models have been studied as feature maps in a quantum Hilbert space\cite{havlicek2019,schuld2019feature} and as kernel methods\cite{schuld2021kernel}, with known obstacles: vanishing gradients at scale\cite{mcclean2018,cerezo2021cost,holmes2022}, concentration of quantum kernels\cite{thanasilp2024}, and the observation that many proposed advantages disappear once a classical model is given the same data\cite{huang2021power,gilfuster2024}.

Three weaknesses recur in the experimental literature, and recent benchmarking work has made them explicit\cite{bowles2024}. First, one circuit is usually trained for one dataset, so nothing is learned about whether a quantum feature map generalises across tasks. Second, the classical comparison is often a single weak baseline rather than the methods that are actually strong on tabular data, where tree ensembles remain hard to beat\cite{grinsztajn2022,shwartzziv2022}. Third, and most important, when a hybrid model works it is rarely established that the quantum part is responsible, since the classical encoder and read-out layers alone can account for much of the performance.

A fourth weakness is specific to ablations, and the first version of this work committed it.
To ask what the entangling gates contribute, one must remove the entangling gates and nothing else.
Setting every shared parameter to zero does more than that: it removes the \circRyTrain\ trainable $R_Y$
and \circRz\ $R_Z$ rotations as well, and collapses the feature map to the fixed function
$z_q=\cos\theta_q$. Any gain measured against that control is the joint contribution of
entanglement \emph{and} of trainable single-qubit rotations, and there is no way to tell from it
which part did the work. This version replaces that control with one that zeroes and freezes only
the \circRzz\ entangling angles. Two of the conclusions of the earlier version do not survive the
change, and we report both reversals in full rather than quietly restating the results.

This paper addresses the points in one experiment. (i)~We train a \emph{single} shared \nQubits-qubit circuit jointly on \nModules\ supervised tasks drawn from public datasets, with a small per-task encoder and head, so that the circuit must serve tasks of different type (binary, multi-class and regression) and different domain. (ii)~We fit four classical models --- regularised linear, random forest, gradient boosting and a neural network --- on exactly the same encoded features and the same splits, and report per-task bootstrap intervals and paired tests across tasks. (iii)~We ablate the quantum part with three controls: one that zeroes and freezes only the entangling angles and so isolates entanglement, one that zeroes every shared parameter and therefore also removes the trainable single-qubit rotations, and one that freezes the circuit at a random initialisation. Comparing the first two separates the contribution of entanglement from that of the rotations, and we then test whether either is related to the entanglement actually present in the trained states.

\begin{figure*}[tb]
\centering\includegraphics[width=\textwidth]{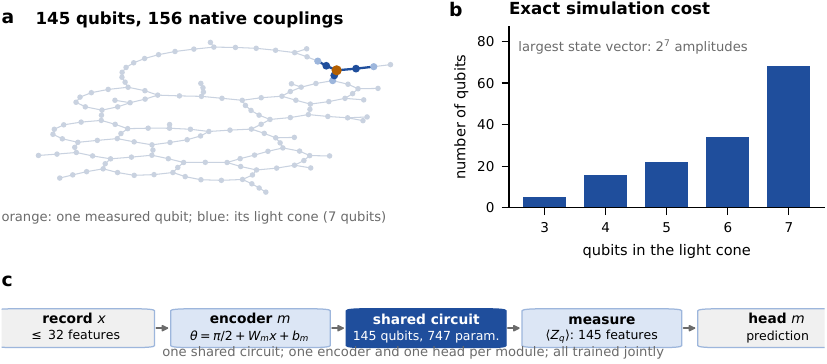}
\caption{\textbf{Model and exact simulation.} \textbf{a},~The \nQubits\ qubits and \nEdges\ native couplings used, with one measured qubit (orange) and its backward light cone (blue). \textbf{b},~Light-cone size over all \nQubits\ measured qubits; the largest exact state vector has $2^{7}$ amplitudes. \textbf{c},~The model: a record enters a per-module linear encoder that produces \nQubits\ rotation angles, the shared circuit is applied, the \nQubits\ measured expectation values $\avg{Z_q}$ form the feature vector, and a per-module linear head produces the prediction.}
\label{fig:model}
\end{figure*}

The circuit is deliberately shallow and hardware-native: its two-qubit terms lie on \nEdges\ native couplings of a \nQubits-qubit subset of an IBM Heron~r2 processor, so that the compiled circuit requires no SWAP gates. This also makes the model exactly simulable: at two entangling layers on a heavy-hex graph, each measured $\avg{Z_q}$ depends on at most seven qubits (Fig.~\ref{fig:model}), so training is performed with exact expectation values and exact gradients, at a cost that is linear in the number of qubits. Exact simulability is a methodological advantage here --- it removes sampling noise from the comparison --- and at the same time it means that the model offers no computational advantage over classical computation; we make no such claim. The circuit is nevertheless a genuine entangling circuit, and the question we can answer precisely is whether that entanglement helps the learning task.

\section{Results}

\subsection{Model}
Each task $m$ (we call them \emph{modules}, after the deployment platform in which they are used) has an input vector $x$ of at most \dMax\ features. A linear encoder maps it to \nQubits\ angles, $\theta = \pi/2 + W_m x + b_m$, and the shared circuit prepares
\begin{equation}
|\psi(\theta)\rangle = U_2\,U_1 \prod_{q} R_Y(\theta_q)\,|0\rangle^{\otimes \nQubits},
\end{equation}
where each layer $U_\ell$ applies $R_{ZZ}(\phi^{(\ell)}_e)$ on all \nEdges\ native couplings followed by single-qubit rotations ($R_Y R_Z$ in the first layer, $R_Y$ in the second). The shared parameters are the $2\times\nEdges=\circRzz$ coupling angles and the
$3\times\nQubits$ single-qubit angles --- \circRyTrain\ $R_Y$ and \circRz\ $R_Z$ --- \nShared\ in
total. The \nQubits\ encoding rotations $R_Y(\theta_q)$ carry no shared parameters of their own, so
the circuit contains \circRyGates\ $R_Y$ gates but only \circRyTrain\ shared $R_Y$ angles; earlier
versions of this paper quoted the gate count where the parameter count was meant. The quantum feature vector is $z_q = \avg{\psi(\theta)|Z_q|\psi(\theta)}$, and a linear head $h_m(z)$ gives the prediction: a logit for binary tasks, class logits for multi-class tasks, a scalar for regression. Encoders and heads add between \encMin\ and \encMax\ parameters per module (\encTotal\ in total).
The shared circuit is therefore \circuitShare\% of the \paramTotal\ trainable parameters and the
classical encoders and heads are \classicalShare\%. That asymmetry is the reason the ablations
below exist: with so small a quantum part, only a controlled ablation can say whether it does
anything, and the figures it returns are correspondingly small.

\subsection{Exact simulation and verification}
With two entangling layers, $Z_q$ in the Heisenberg picture is supported on the qubits within graph distance two of $q$. On this layout that set contains at most seven qubits (Fig.~\ref{fig:model}b), so each $\avg{Z_q}$ is computed from a state vector of at most $2^{7}$ amplitudes, batched over records. Training therefore uses exact expectation values and exact (automatic-differentiation) gradients; no shot noise enters the optimisation.

Four checks support the implementation, all in the released test suite (\nTests\ tests). The light-cone values agree with a full state-vector simulation of the same circuit on a connected 11-qubit subgraph to better than $10^{-5}$. The automatic-differentiation gradients agree with the parameter-shift rule\cite{mitarai2018,schuld2019grad} for every parameter family to better than $10^{-4}$. With the shared parameters set to zero the model reduces exactly to $z_q=\cos\theta_q$, the product-state ablation used below. Finally, the Qiskit circuit built for hardware reproduces the simulator's $\avg{Z_q}$ exactly on a 9-qubit subgraph, and its compiled form on the full layout has depth \hwDepth\ with \hwTwoQ\ two-qubit gates and \hwSwap\ SWAP gates.

\subsection{Datasets and training}
Each module is paired with one public labelled dataset whose prediction task matches the module's purpose (Table~\ref{tab:data}); eight come from OpenML\cite{openml} and ten from public Kaggle datasets, and they include well-studied benchmarks such as credit-card fraud\cite{dalpozzolo2015}, the Statlog shuttle data, Bioresponse, the UCI credit-default data\cite{yeh2009}, KDD~Cup~99\cite{tavallaee2009}, AI4I~2020 predictive maintenance\cite{matzka2020}, the electricity demand series\cite{harries1999} and GDSC drug-sensitivity data\cite{iorio2016}. Splits are 60/20/20 with all preprocessing (imputation, scaling, one-hot encoding, text vectorisation and a principal-component projection to at most \dMax\ inputs) fitted on the training part only. The two time series are split chronologically, and the protein and battery datasets are split by protein and by cell, so that no group appears in two parts; the remaining \nRandomSplit\ modules use random record splits, and Supplementary Table~\ref{si:protocol} states the protocol of each module, which Limitations~(iii) discusses as the main threat to the per-module numbers. Working sets are capped at \capTrain/\capVal/\capTest\ records.

The module names in Table~\ref{tab:data} are the names the deployment platform uses, and several of
them are broader than the learning problem actually solved. Readers should take the \emph{Type} and
\emph{Metric} columns of that table, and the target definitions of Supplementary
Table~\ref{si:targets}, as the definition of each task. Three cases are worth naming here:
``Protein Folding Prediction'' is three-state secondary-structure classification of single
residues, not structure prediction; ``Energy Demand Forecasting'' is next-period
price-direction classification on the electricity series, not demand regression; and ``Satellite
Orbit Prediction'' is regression of a propagation-error quantity, not ephemeris generation.

\begin{figure}[tb]
\centering\includegraphics[width=\columnwidth]{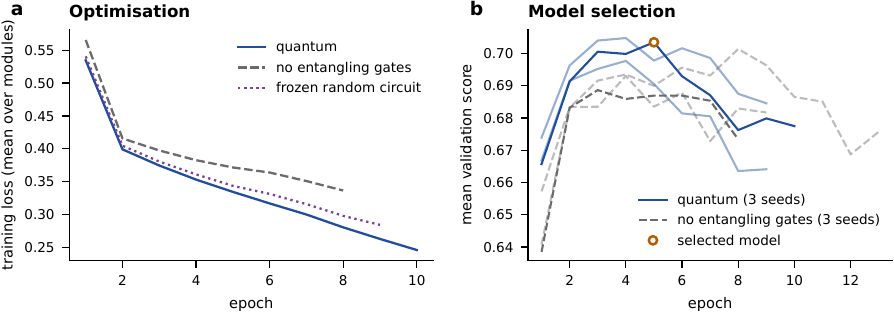}
\caption{\textbf{Training.} \textbf{a},~Training loss averaged over the \nModules\ modules for the three model variants. \textbf{b},~Mean validation score per epoch for three seeds of the quantum model and of the no-entanglement ablation; the circle marks the selected model.}
\label{fig:training}
\end{figure}

All \nModules\ modules are trained together: mini-batches of \batch\ records from different modules are interleaved at random within each epoch and optimised with Adam (learning rate \lrBackbone\ for the shared circuit, \lrOther\ for encoders and heads), and the model with the best mean validation score is kept (patience \patience). The training loss falls from \lossFirst\ to \lossLast\ over \epochsRun\ epochs; the mean validation score peaks at \valBest\ at epoch~\bestEpoch\ and then declines as the model begins to overfit (Fig.~\ref{fig:training}). One run takes \trainMinutes~min on two CPU cores (\minutesPerEpoch~min per epoch). The fixed-cosine control, which needs no circuit simulation, trains in \productMinutes~min and
peaks at \valBestProduct; the entanglement-free control, added in version~2.0, simulates no
entangling gates either and trains in well under a minute per seed. Three seeds were run; the mean test score varies by \sdQseed\ between seeds, and the median per-module standard deviation is \medSeedSd\ (maximum \maxSeedSd).

\begin{table*}[tb]
\centering\footnotesize
\caption{\textbf{The \nModules\ modules and their datasets.} Train and test are the number of records after capping. The full source strings, including the sub-sampling rules for imbalanced sources, are in \texttt{kqm\_qml/data.py}.}
\label{tab:data}
\setlength{\tabcolsep}{4pt}
\begin{tabularx}{\textwidth}{@{}rlXllrr@{}}
\toprule
\# & Module & Dataset & Type & Metric & Train & Test \\
\midrule
9 & Fraud Detection & OpenML 1597 creditcard (ULB) & 2-class & ROC-AUC & 2{,}000 & 500 \\
10 & Anomaly Detection & OpenML 40685 Statlog Shuttle (NASA) & 2-class & ROC-AUC & 2{,}000 & 500 \\
11 & Pharma Activity Prediction & OpenML 4134 Bioresponse (Boehringer Ingelheim) & 2-class & ROC-AUC & 2{,}000 & 500 \\
12 & Risk Assessment & OpenML 31 credit-g & 2-class & ROC-AUC & 600 & 200 \\
13 & Protein Folding Prediction & Kaggle alfrandom/protein-secondary-structure (PDB/PISCES) & multi-class & macro-F1 & 2{,}000 & 500 \\
14 & Cancer Treatment Personalization & Kaggle samiraalipour/genomics-of-drug-sensitivity-in-cancer-gdsc (GDSC2) & regression & $R^2$ & 2{,}000 & 500 \\
15 & Clinical Trial Patient Matching & Kaggle auriml/eligibilityforcancerclinicaltrials & 2-class & ROC-AUC & 2{,}000 & 500 \\
16 & Network Intrusion Detection & OpenML 1113 KDDCup99 (10\%) & multi-class & macro-F1 & 2{,}000 & 500 \\
18 & Credit Default Prediction & OpenML 42477 default-of-credit-card-clients & 2-class & ROC-AUC & 2{,}000 & 500 \\
19 & Supply Chain Disruption Prediction & Kaggle shashwatwork/dataco-smart-supply-chain-for-big-data-analysis & 2-class & ROC-AUC & 2{,}000 & 500 \\
20 & Crop Yield Prediction & Kaggle patelris/crop-yield-prediction-dataset (FAO, World Bank) & regression & $R^2$ & 2{,}000 & 500 \\
21 & Livestock Disease Outbreak & Kaggle anmol420/animal-disease-prediction & multi-class & macro-F1 & 1{,}930 & 500 \\
22 & Equipment Failure Prediction & OpenML 42890 AI4I 2020 & 2-class & ROC-AUC & 2{,}000 & 500 \\
23 & Satellite Orbit Prediction & Kaggle idawoodjee/predict-the-positions-and-speeds-of-600-satellites (IDAO 2020) & regression & $R^2$ & 2{,}000 & 500 \\
24 & Battery Degradation Prediction & Kaggle yashxss/nasa-battery-cycle-level-dataset (NASA PCoE) & regression & $R^2$ & 988 & 375 \\
25 & Energy Demand Forecasting & OpenML 151 electricity (NSW) & 2-class & ROC-AUC & 2{,}000 & 500 \\
26 & Algo Trading & Kaggle dgawlik/nyse & 2-class & ROC-AUC & 2{,}000 & 500 \\
27 & Space Debris Tracking & Kaggle kandhalkhandeka/satellites-and-debris-in-earths-orbit (Space-Track) & multi-class & macro-F1 & 2{,}000 & 500 \\
\bottomrule
\end{tabularx}
\end{table*}

\begin{table*}[tb]
\centering\footnotesize
\caption{\textbf{Data provenance.} Every dataset is public and is fetched by
\texttt{scripts/download\_data.py}; the repository identifiers below are parsed out of that script,
so this table and the download cannot disagree. \nOpenml\ datasets come from OpenML\cite{openml} and
\nKaggle\ from public Kaggle datasets, fetched through the public download endpoint with no account
key. ``Originating source'' names the body that produced the data where the repository records it.
Resolvable URLs for every row, and the licence stated by each repository, are in
\texttt{export/DATA\_SOURCES.md} of the release package. No dataset was altered beyond the capping,
sub-sampling and feature selection described in \texttt{kqm\_qml/data.py}.}
\label{tab:prov}
\setlength{\tabcolsep}{4pt}
\begin{tabularx}{\textwidth}{@{}rlXXl@{}}
\toprule
\# & Module & Repository & Identifier & Originating source \\
\midrule
9 & Fraud Detection & OpenML & data\_id 1597 & ULB \\
10 & Anomaly Detection & OpenML & data\_id 40685 & NASA \\
11 & Pharma Activity Prediction & OpenML & data\_id 4134 & Boehringer Ingelheim \\
12 & Risk Assessment & OpenML & data\_id 31 & -- \\
13 & Protein Folding Prediction & Kaggle & alfrandom/\allowbreak protein-\allowbreak secondary-\allowbreak structure & PDB/PISCES \\
14 & Cancer Treatment Personalization & Kaggle & samiraalipour/\allowbreak genomics-\allowbreak of-\allowbreak drug-\allowbreak sensitivity-\allowbreak in-\allowbreak cancer-\allowbreak gdsc & GDSC2 \\
15 & Clinical Trial Patient Matching & Kaggle & auriml/\allowbreak eligibilityforcancerclinicaltrials & -- \\
16 & Network Intrusion Detection & OpenML & data\_id 1113 & -- \\
18 & Credit Default Prediction & OpenML & data\_id 42477 & -- \\
19 & Supply Chain Disruption Prediction & Kaggle & shashwatwork/\allowbreak dataco-\allowbreak smart-\allowbreak supply-\allowbreak chain-\allowbreak for-\allowbreak big-\allowbreak data-\allowbreak analysis & -- \\
20 & Crop Yield Prediction & Kaggle & patelris/\allowbreak crop-\allowbreak yield-\allowbreak prediction-\allowbreak dataset & FAO, World Bank \\
21 & Livestock Disease Outbreak & Kaggle & anmol420/\allowbreak animal-\allowbreak disease-\allowbreak prediction & -- \\
22 & Equipment Failure Prediction & OpenML & data\_id 42890 & -- \\
23 & Satellite Orbit Prediction & Kaggle & idawoodjee/\allowbreak predict-\allowbreak the-\allowbreak positions-\allowbreak and-\allowbreak speeds-\allowbreak of-\allowbreak 600-\allowbreak satellites & IDAO 2020 \\
24 & Battery Degradation Prediction & Kaggle & yashxss/\allowbreak nasa-\allowbreak battery-\allowbreak cycle-\allowbreak level-\allowbreak dataset & NASA PCoE \\
25 & Energy Demand Forecasting & OpenML & data\_id 151 & NSW \\
26 & Algo Trading & Kaggle & dgawlik/\allowbreak nyse & -- \\
27 & Space Debris Tracking & Kaggle & kandhalkhandeka/\allowbreak satellites-\allowbreak and-\allowbreak debris-\allowbreak in-\allowbreak earths-\allowbreak orbit & Space-Track \\
\bottomrule
\end{tabularx}
\end{table*}

\subsection{Test performance}
\begin{figure*}[tb]
\centering\includegraphics[width=0.86\textwidth]{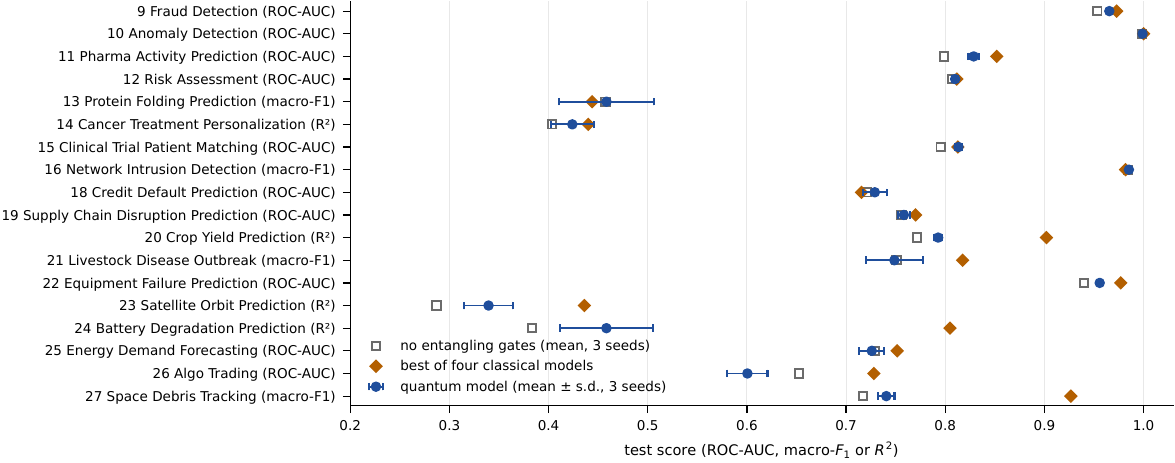}
\caption{\textbf{Test score per module.} Blue: the quantum model (mean $\pm$ s.d.\ over \nSeeds\ seeds). Open squares: the same model with the entangling gates removed. Orange diamonds: the best of four classical models fitted on the same features and split. The metric is ROC-AUC for two-class modules, macro-$F_1$ for multi-class modules and $R^2$ for regression modules; higher is better throughout.}
\label{fig:modules}
\end{figure*}

On the held-out test sets the quantum model reaches a mean score of \meanQseed\ over the \nModules\ modules (Fig.~\ref{fig:modules}, Table~\ref{tab:results}). Performance is high where the task is close to separable --- anomaly detection (\,$0.999$ ROC-AUC\,), network intrusion detection (macro-$F_1$ $0.985$), fraud detection ($0.965$) --- and low where the chosen target is intrinsically hard from the available features, such as single-residue protein secondary structure (macro-$F_1$ $0.458$) and orbit-propagation error ($R^2$ $0.339$).

Because the three metrics are not commensurable, the comparison is also given per metric in Table~\ref{tab:metric}. Against the entanglement-free control the quantum model is \perMetricAucQuantum\ against
\perMetricAucNoEntangle\ ROC-AUC on the \perMetricAucN\ two-class modules,
\perMetricFoneQuantum\ against \perMetricFoneNoEntangle\ macro-$F_1$ on the \perMetricFoneN\
multi-class modules and \perMetricRsqQuantum\ against \perMetricRsqNoEntangle\ $R^2$ on the
\perMetricRsqN\ regression modules. The difference is largest on the regression modules in every
pairing. Any statement about what the circuit contributes therefore has to be read against the task
type, which the pooled mean of \meanQ\ conceals.

Against classical models fitted on the same features and splits, the quantum model is better than the regularised linear model on \pwLinear\ of \nModules\ modules (sign test $P=\ppLinear$, Wilcoxon $P=\pwilLinear$, median difference $\pmedLinear$) and indistinguishable from the neural network (\pwMlp/\plMlp, $P=\ppMlp$). Random forests and gradient boosting are stronger on average (\meanRandomForest\ and \meanGradientBoosting\ against \meanQseed; Table~\ref{tab:paired}), chiefly on modules whose targets depend on sharp thresholds and interactions --- crop yield, livestock disease, space-debris class and battery state of health. Taking for each module the best of the four classical models --- a deliberately favourable reference, since the selection uses test-set information --- gives \meanBestBase, and that reference is better than the quantum model on \plBestClassical\ of \nModules\ modules (Wilcoxon $P=\pwilBestClassical$). Based on 2{,}000 bootstrap resamples of the test records of seed~0, the quantum model is significantly below that reference on \ciBelowBase\ modules and significantly above it on \ciAboveBase\ (Supplementary Table~\ref{si:intervals}). All four baselines use library defaults while the quantum model was trained and selected against a validation split, so this comparison is biased in the quantum model's favour and still goes against it. We make no claim of advantage; the comparison establishes that the model is in the range of standard classical methods on tabular data, and below the stronger of them.

\begin{table*}[tb]
\centering\footnotesize
\caption{\textbf{Test scores.} Quantum: mean $\pm$ s.d.\ over \nSeeds\ seeds. \emph{No ent.\
gates}: the \circRzz\ entangling angles frozen at zero, every single-qubit rotation still
trainable (mean of \nSeeds\ seeds) --- the control of v2.0. \emph{Fixed cosine}: all \nShared\
shared parameters zero, which also removes the trainable rotations --- the control of v1.1,
retained for comparison. Frozen: untrained random circuit. The four classical models are fitted on the same features and splits. Metric as in Table~\ref{tab:data}; higher is better.}
\label{tab:results}
\setlength{\tabcolsep}{4pt}
\begin{tabular}{@{}rllcccccccc@{}}
\toprule
 & & & & No ent. & Fixed & & & & & \\
\# & Module & Metric & Quantum & gates & cosine & Frozen & Linear & RF & GB & MLP \\
\midrule
9 & Fraud Detection & ROC-AUC & 0.965\,$\pm$\,0.001 & 0.961 & 0.956 & 0.970 & 0.933 & 0.929 & 0.973 & 0.921 \\
10 & Anomaly Detection & ROC-AUC & 0.999\,$\pm$\,0.000 & 0.999 & 0.997 & 0.998 & 0.994 & 1.000 & 1.000 & 0.999 \\
11 & Pharma Activity Prediction & ROC-AUC & 0.829\,$\pm$\,0.005 & 0.820 & 0.791 & 0.823 & 0.773 & 0.852 & 0.846 & 0.829 \\
12 & Risk Assessment & ROC-AUC & 0.810\,$\pm$\,0.003 & 0.813 & 0.802 & 0.809 & 0.812 & 0.804 & 0.795 & 0.796 \\
13 & Protein Folding Prediction & macro-$F_1$ & 0.458\,$\pm$\,0.048 & 0.444 & 0.461 & 0.438 & 0.438 & 0.377 & 0.433 & 0.444 \\
14 & Cancer Treatment Personalization & $R^2$ & 0.424\,$\pm$\,0.022 & 0.415 & 0.396 & 0.420 & 0.400 & 0.440 & 0.435 & 0.391 \\
15 & Clinical Trial Patient Matching & ROC-AUC & 0.813\,$\pm$\,0.004 & 0.809 & 0.789 & 0.806 & 0.779 & 0.795 & 0.796 & 0.813 \\
16 & Network Intrusion Detection & macro-$F_1$ & 0.985\,$\pm$\,0.001 & 0.983 & 0.984 & 0.988 & 0.978 & 0.978 & 0.982 & 0.978 \\
18 & Credit Default Prediction & ROC-AUC & 0.729\,$\pm$\,0.012 & 0.718 & 0.716 & 0.723 & 0.710 & 0.710 & 0.694 & 0.716 \\
19 & Supply Chain Disruption Prediction & ROC-AUC & 0.758\,$\pm$\,0.006 & 0.751 & 0.763 & 0.752 & 0.770 & 0.739 & 0.750 & 0.767 \\
20 & Crop Yield Prediction & $R^2$ & 0.793\,$\pm$\,0.004 & 0.796 & 0.740 & 0.789 & 0.736 & 0.902 & 0.878 & 0.828 \\
21 & Livestock Disease Outbreak & macro-$F_1$ & 0.749\,$\pm$\,0.029 & 0.751 & 0.718 & 0.742 & 0.738 & 0.783 & 0.817 & 0.749 \\
22 & Equipment Failure Prediction & ROC-AUC & 0.956\,$\pm$\,0.001 & 0.957 & 0.932 & 0.961 & 0.921 & 0.977 & 0.971 & 0.336 \\
23 & Satellite Orbit Prediction & $R^2$ & 0.339\,$\pm$\,0.025 & 0.313 & 0.287 & 0.344 & 0.314 & 0.436 & 0.434 & 0.359 \\
24 & Battery Degradation Prediction & $R^2$ & 0.458\,$\pm$\,0.047 & 0.403 & 0.314 & 0.307 & 0.227 & 0.684 & 0.525 & 0.805 \\
25 & Energy Demand Forecasting & ROC-AUC & 0.726\,$\pm$\,0.013 & 0.706 & 0.761 & 0.710 & 0.752 & 0.716 & 0.728 & 0.748 \\
26 & Algo Trading & ROC-AUC & 0.601\,$\pm$\,0.020 & 0.580 & 0.696 & 0.607 & 0.728 & 0.633 & 0.602 & 0.657 \\
27 & Space Debris Tracking & macro-$F_1$ & 0.741\,$\pm$\,0.008 & 0.721 & 0.759 & 0.720 & 0.737 & 0.927 & 0.915 & 0.742 \\
\bottomrule
\end{tabular}
\end{table*}

\subsection{What the entangling layers contribute}
Two controls are needed, and they answer different questions. The \emph{fixed-cosine} control sets
every shared parameter to zero, which leaves $z_q=\cos\theta_q$: a fixed element-wise
non-linearity on a linear map of the input. It removes the entangling gates \emph{and} the
\circRyTrain\ trainable $R_Y$ and \circRz\ $R_Z$ rotations at once, so a gain against it cannot be
attributed to entanglement. The \emph{entanglement-free} control zeroes and freezes only the
\circRzz\ entangling angles and leaves every single-qubit rotation trainable; against this control,
and only against this one, a difference is the contribution of the entangling gates. Both controls
keep the encoder and head parameter counts unchanged.

Against the entanglement-free control the quantum model scores \meanQ\ against \meanNoEnt, a mean
difference of \vsNoEntMean. On the seed-averaged per-module scores --- the unit used for every
paired comparison in this paper (Methods) --- the full model is higher on \vsNoEntWins\ of
\nModules\ modules and lower on \vsNoEntLosses\ (sign test $P=\vsNoEntPSign$, Wilcoxon
$P=\vsNoEntPWilcoxon$; median \vsNoEntMedian). Seed by seed the result is not stable: the three
seeds give \vsNoEntSeedZeroWins/\vsNoEntSeedZeroLosses\ ($P=\vsNoEntSeedZeroPSign$),
\vsNoEntSeedOneWins/\vsNoEntSeedOneLosses\ ($P=\vsNoEntSeedOnePSign$) and
\vsNoEntSeedTwoWins/\vsNoEntSeedTwoLosses\ ($P=\vsNoEntSeedTwoPSign$). The third seed is an exact
tie in wins and losses but not in mean difference: the per-seed mean differences are
\vsNoEntSeedZeroMean, \vsNoEntSeedOneMean\ and \vsNoEntSeedTwoMean, so the direction of the effect
is \emph{not} the same in all three seeds, and the pooled figure of \vsNoEntMean\ averages one
seed that reverses it. Resampling the \nModules\ modules gives a 95\% interval of \vsNoEntCi\ for
the pooled difference, but treating the seed as the unit of replication --- the correct unit for a
claim about the architecture rather than about these particular runs --- gives
$\vsNoEntMean\pm$ a standard deviation of \vsNoEntSeedSd\ over three runs, a 95\% interval of
\vsNoEntSeedCi\ that includes zero. We therefore report the entangling contribution as preliminary
evidence from a three-seed design, not as an established effect. The seed spread of the mean test score is itself larger for the control (\sdNoEnt) than
for the full model (\sdQ), which is part of why a three-seed design cannot settle an effect of this
size.

Against the fixed-cosine control the apparent effect is larger, \vsProdMean\ with
\vsProdWins/\vsProdLosses\ ($P=\vsProdPSign$). The difference between the two controls is what the
trainable single-qubit rotations contribute on their own: \rotWins/\rotLosses\ modules, median
\rotMedian, mean \rotMean, $P=\rotPSign$. The fixed-cosine control therefore overstates the
entangling contribution by \rotMean\ of the \vsProdMean\ it reports --- \rotShareMean\ by the mean,
\rotShareMedian\ by the median --- and the overstatement is not itself significant. The next subsection shows why no
difference in representational capacity should be expected between the two controls at all.

The contribution is uneven across task types (Table~\ref{tab:metric}): against the
entanglement-free control the mean gain is \perMetricRsqGainVsNoEntangle\ in $R^2$ on the
\perMetricRsqN\ regression modules, \perMetricFoneGainVsNoEntangle\ in macro-$F_1$ on the
\perMetricFoneN\ multi-class modules and \perMetricAucGainVsNoEntangle\ in ROC-AUC on the
\perMetricAucN\ two-class modules. No group reaches significance on the sign test at this sample
size (two-class \pmAucSign, multi-class \pmFoneSign, regression \pmRsqSign); on the Wilcoxon test
the two-class group does ($P=\pmAucWil$) and the other two do not. Bootstrap intervals for the mean
difference within each group are \pmAucCi\ (two-class), \pmFoneCi\ (multi-class) and \pmRsqCi\
(regression). Because the three metrics are not commensurable, we also report a scale-free summary:
dividing each module's difference by the standard deviation of that module's scores across the
three variants gives a mean standardised effect of \stdEffect\ with Wilcoxon $P=\stdEffectP$. The
pooled mean of \meanQ\ is reported for continuity with the earlier version and is not the quantity
on which any conclusion here rests.

A trained circuit still does better than a frozen random one, on \vsFrozenWins/\vsFrozenLosses\
modules (sign test $P=\vsFrozenPSign$, Wilcoxon $P=\vsFrozenPWilcoxon$), so what benefit there is
comes from optimising the circuit rather than from the extra non-linearity of an arbitrary one.

\begin{figure}[tb]
\centering\includegraphics[width=\columnwidth]{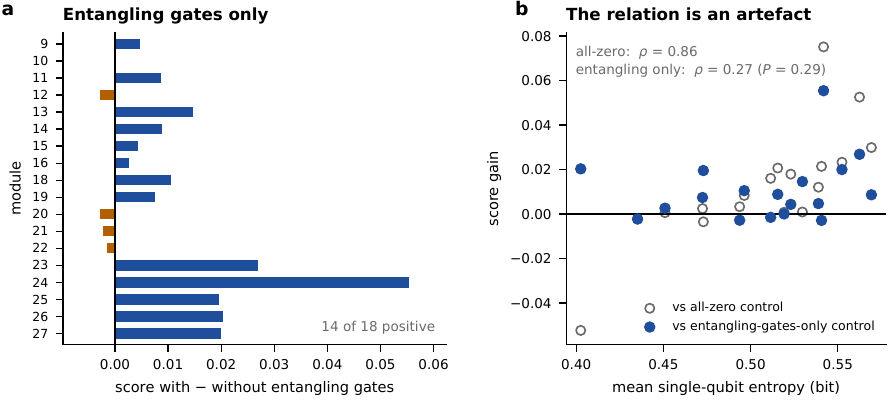}
\caption{\textbf{The contribution of the entangling gates, and why the earlier correlation was an
artefact.} \textbf{a},~Per-module difference between the full model and the entanglement-free
control, which freezes only the \circRzz\ entangling angles and leaves every single-qubit rotation
trainable; seed means over \nSeeds\ seeds. \textbf{b},~The same gain against the mean single-qubit
entanglement entropy of the trained states, shown for both controls. Hollow circles: gain measured
against the all-zero control used in version~1.1, which also removed the trainable rotations
($\rho=\entProdRho$). Filled circles: gain against the entanglement-free control
($\rho=\entNoEntRho$, $P=\entNoEntP$). The relation visible in the first series is a property of
that control, not of entanglement.}
\label{fig:ablation}
\end{figure}

\begin{table*}[tb]
\centering\footnotesize
\caption{\textbf{Results by metric.} The \nModules\ modules split into \nAuc\ two-class modules scored by ROC-AUC, \nFone\ multi-class modules scored by macro-$F_1$ and \nRtwo\ regression modules scored by $R^2$. Within each group the table gives the mean score of each model, the mean gain of the quantum model over the no-entanglement ablation, and the wins/losses/ties of that comparison. The three groups are not commensurable and are never averaged in any inference in this paper.}
\label{tab:metric}
\setlength{\tabcolsep}{4pt}
\begin{tabular}{@{}lrcccccccccc@{}}
\toprule
Metric & $n$ & Quantum & No ent. & Gain & W/L/T & Frozen & Linear & RF & GB & MLP & Best cl. \\
\midrule
ROC-AUC & 10 & 0.819 & 0.811 & +0.007 & 8/2/0 & 0.816 & 0.817 & 0.815 & 0.816 & 0.758 & 0.839 \\
macro-$F_1$ & 4 & 0.733 & 0.724 & +0.009 & 3/1/0 & 0.722 & 0.723 & 0.766 & 0.787 & 0.728 & 0.793 \\
$R^2$ & 4 & 0.504 & 0.482 & +0.022 & 3/1/0 & 0.465 & 0.419 & 0.615 & 0.568 & 0.596 & 0.646 \\
\bottomrule
\end{tabular}
\end{table*}

\begin{table}[tb]
\centering\footnotesize
\caption{\textbf{Paired comparisons across the \nModules\ modules.} Wins/losses/ties for the quantum model, the median per-module difference, and the $P$ values of the paired sign test and the Wilcoxon signed-rank test. Every row uses the same unit: the per-module test score of the quantum model averaged over the \nSeeds\ seeds, paired against the comparator (Methods). Per-seed results for the two ablations are in Supplementary Table~\ref{si:seedpaired}; \emph{Best of four classical} selects, per module, the best of the four models on the test set and is therefore a favourable reference rather than an unbiased baseline.}
\label{tab:paired}
\setlength{\tabcolsep}{4pt}
\begin{tabular}{@{}lcccc@{}}
\toprule
Reference & W/L/T & Median & $P_{\text{sign}}$ & $P_{\text{Wilcoxon}}$ \\
\midrule
No entangling gates (entangling angles frozen) & 14/4/0 & +0.008 & 0.031 & 0.001 \\
Fixed cosine (all shared parameters zero) & 15/3/0 & +0.010 & 0.008 & 0.009 \\
Frozen random circuit & 13/5/0 & +0.005 & 0.096 & 0.027 \\
Linear / ridge & 14/4/0 & +0.019 & 0.031 & 0.027 \\
Random forest & 8/10/0 & -0.009 & 0.815 & 0.229 \\
Gradient boosting & 6/12/0 & -0.005 & 0.238 & 0.181 \\
Neural network (MLP) & 9/9/0 & +0.000 & 1.000 & 1.000 \\
Best of four classical, per module & 4/14/0 & -0.019 & 0.031 & 0.003 \\
\bottomrule
\end{tabular}
\end{table}

\subsection{The two controls span the same function class}
The difference between the two controls is not a difference in what they can represent. With the
entangling angles frozen at zero the circuit factorises, and the measured observable on each qubit
has a closed form. Qubit $q$ receives the encoded angle $\theta_q$, then $R_Y(\alpha^{(1)}_q)$,
$R_Z(\beta_q)$ and $R_Y(\alpha^{(2)}_q)$, so
\begin{equation}
\avg{Z_q}=\cos\alpha^{(2)}_q\cos\!\big(\theta_q{+}\alpha^{(1)}_q\big)
         -\sin\alpha^{(2)}_q\cos\beta_q\,\sin\!\big(\theta_q{+}\alpha^{(1)}_q\big),
\label{eq:prod}
\end{equation}
which is $R_q\cos(\theta_q+c_q)$ with amplitude
$R_q=\sqrt{\cos^{2}\alpha^{(2)}_q+\sin^{2}\alpha^{(2)}_q\cos^{2}\beta_q}\in[0,1]$ and phase
$c_q=\alpha^{(1)}_q-\operatorname{atan2}\!\big({-}\sin\alpha^{(2)}_q\cos\beta_q,\,\cos\alpha^{(2)}_q\big)$.
We checked \eqref{eq:prod} against a direct state-vector evaluation on \propDraws\ random parameter
draws; the largest discrepancy is $\propErr$.

\textbf{Proposition.} \emph{With the entangling angles frozen at zero, the entanglement-free circuit
and the fixed-cosine circuit realise the same class of prediction functions.} The encoded angle is
$\theta_q=\pi/2+(Wx+b)_q$ with trainable bias $b$, and the head is linear in the \nQubits\ measured
values with unconstrained weights $w$. Given any entanglement-free parameters, the fixed-cosine
model with $b'_q=b_q+c_q$ and $w'_q=R_q\,w_q$ produces identical outputs on every input; conversely
$w_q=w'_q/R_q$ inverts the map wherever $R_q>0$. The amplitude is absorbed by the head and the phase
by the encoder bias, so neither control is the more expressive of the two. The equivalence is of
function classes, not of training runs: the two parameterisations have different gradients, so they
need not reach the same solution, and a penalty on the head weights would break the correspondence
because $w'_q=R_qw_q$ changes their norm.

Two things follow. First, the gap between the two controls measures parameterisation and
optimisation, not capacity, and the trainable rotations should not be credited with expanding what
the circuit can express; the earlier version's reading of that gap was wrong in kind as well as in
size. Second, the measurement agrees: the difference between the controls is \rotWins/\rotLosses\
modules, mean \rotMean, $P=\rotPSign$ --- indistinguishable from zero, which is what the
proposition predicts. The argument does not extend to the full circuit. With the entangling angles
free the state is not a product state, \eqref{eq:prod} does not hold, and the comparison of the
full circuit against the entanglement-free control remains a comparison between different function
classes. It does mean that any future ablation of this architecture should use the
entanglement-free control, because the fixed-cosine control differs from it by a reparameterisation
rather than by a model class.

\subsection{Capacity and generalisation}
We scored every module on its training, validation and test split for all three variants and all
\nSeeds\ seeds (Table~\ref{tab:capacity}, Supplementary Table~\ref{si:splitscores}). Against the
fixed-cosine control the entangling layers look like added capacity: that control reaches
\capProdTrain\ on training and \capProdTest\ on test, below the full model on both. Against the
entanglement-free control the picture reverses. That control reaches \capNoEntTrain\ on the
training splits --- \emph{higher} than the full model's \capQTrain --- while reaching only
\capNoEntTest\ on test against \capQTest, so its train--test gap is $+\capNoEntGap$ against
$+\capQGap$ for the full model.

Under the training protocol investigated here, then, the entangling layers are associated with a
smaller train--test gap, which is consistent with a regularisation-like effect; the mechanism is
not established. A lower training score does not by itself show lower representational capacity,
and in this case it cannot: the full circuit contains the entanglement-free circuit as the special
case $\phi=0$, so its capacity is at least as large by construction. Differences in optimisation
difficulty, gradient scale, initialisation, the epoch at which validation selected the model, and
the effective rather than nominal complexity of the two parameterisations are all consistent with
what we see, and we have not separated them. The experiment that would is a comparison of the
entangling layers against conventional regularisers --- weight decay and earlier stopping on the
entanglement-free control, tuned to match its training score to the full model's --- which this work
does not contain.

The train--test gap is small on most modules --- under $0.10$ on \nGapSmall\ of \nModules\ --- and
concentrated in four: battery state of health ($+\gapMax$), energy demand, protein secondary
structure and cancer treatment response. Two of these are the group-split modules, where the gap
partly reflects differences between held-out groups rather than memorisation: on module~24 the same
trained model scores $R^2=-0.109$ on the validation cell and $0.458$ on the test cell, which bounds
how precisely any single number can describe that module.

\begin{table}[tb]
\centering\footnotesize
\caption{\textbf{Capacity and generalisation.} Mean score over the \nModules\ modules on each
split, averaged over the \nSeeds\ seeds, and the mean train--test gap. Both controls are shown
because they answer different questions and give opposite answers here: against the
entanglement-free control the entangling gates \emph{lower} the training score
(\capNEDeltaTrain) while raising the test score (\capNEDeltaTest), whereas against the
fixed-cosine control, which also removes the trainable rotations, they appear to raise both
(\capFCDeltaTrain\ and \capFCDeltaTest). Version~1.1 reported only the second comparison.
Per-module values are in Supplementary Table~\ref{si:splitscores}.}
\label{tab:capacity}
\setlength{\tabcolsep}{5pt}
\begin{tabular}{@{}lcccc@{}}
\toprule
Variant & Train & Validation & Test & Train $-$ test \\
\midrule
Quantum (full circuit) & \capQTrain & \capQVal & \capQTest & $+\capQGap$ \\
No entangling gates (v2.0 control) & \capNETrain & \capNEVal & \capNETest & $+\capNEGap$ \\
Fixed cosine (v1.1 control) & \capFCTrain & \capFCVal & \capFCTest & $+\capFCGap$ \\
\midrule
Quantum $-$ no entangling gates & \capNEDeltaTrain & --- & \capNEDeltaTest & \\
Quantum $-$ fixed cosine & \capFCDeltaTrain & --- & \capFCDeltaTest & \\
\bottomrule
\end{tabular}
\end{table}

\subsection{Entanglement of the trained states}
For each module we computed the exact reduced density matrix $\rho_q$ of every qubit from its light
cone, on \entRecords\ test records, and its von Neumann entropy
$S_q=-\mathrm{tr}\,\rho_q\log_2\rho_q$; as a check, $\mathrm{tr}(\rho_q Z)$ reproduces the
light-cone $\avg{Z_q}$ to $\entCheck$. The trained states are substantially entangled: the mean
single-qubit entropy over all modules is \meanEntropy\ bit, with many qubits close to the maximally
mixed value of one bit (Supplementary Table~\ref{si:ent}).

The first version of this work reported a strong rank correlation between that entropy and the
per-module gain, and offered it as a candidate diagnostic for deciding whether a quantum layer is
worth including. That correlation does not survive the correct control. Against the fixed-cosine
control it is $\rho=\entProdRho$ ($P=\entProdP$, bootstrap interval \entProdCi; per seed
\entProdSeedZeroRho, \entProdSeedOneRho, \entProdSeedTwoRho). Against the entanglement-free control
it falls to $\rho=\entNoEntRho$ ($P=\entNoEntP$, interval \entNoEntCi; per seed
\entNoEntSeedZeroRho, \entNoEntSeedOneRho, \entNoEntSeedTwoRho) --- an interval that spans zero
comfortably, and a within-seed association indistinguishable from none. Removing the rank effect of
task difficulty leaves $\rho=\entNoEntPartialRho$ ($P=\entNoEntPartialP$,
$\mathrm{df}=\entNoEntPartialDf$), so the collapse is not explained away by a confounder either
(Fig.~\ref{fig:ablation}b).

The explanation is the control, not the measurement. The fixed-cosine control removes the trainable
rotations, and the modules on which those rotations help most are not independent of the modules
whose trained states end up most entangled; correlating the gain against that control with entropy
therefore measures partly the rotations and partly nothing at all. We withdraw the diagnostic
proposed in the earlier version. On the present evidence the entanglement entropy of a trained state
carries no usable information about whether its entangling layers helped.

The feature geometry changes in the same direction but much less: the participation ratio of the
singular values of the \nQubits-dimensional feature matrix averages \effQ\ for the quantum model
against \effP\ for the fixed-cosine control. The entangling layers therefore do not mainly act by
raising the rank of the feature map.

\subsection{Complete metric set, and the cost of an untuned threshold}
The research protocol scored every two-class module by ROC-AUC and read its operating behaviour
off a fixed 0.5 decision threshold. ROC-AUC evaluates the ranking across all thresholds and is
threshold-free; recall, precision and $F_1$ belong to one chosen threshold, and the protocol
reported only the first of the two.
Reporting the full metric set --- accuracy, precision, recall, specificity, $F_1$, Matthews
correlation and the confusion counts, for every module, variant and seed (\nMetricRows\ rows,
released with the code) --- shows that this hid a problem of its own. For the quantum model, mean ROC-AUC over the
\nBinary\ two-class modules is \meanAucBinary, but mean recall at 0.5 is \qThrRecallHalf\ and mean
precision \qThrPrecHalf. The extreme case is module~\worstRecallModule\
(\worstRecallName): ROC-AUC \worstRecallAuc, recall \worstRecallValue, with
\worstRecallMissed\ of \worstRecallPositives\ real events missed at a positive rate of
\worstRecallPosRate.

This is a property of the threshold, not of the model. Choosing the threshold on the validation
split alone --- never on test --- raises the quantum model's mean test recall across the \nBinary\
modules from \qThrRecallHalf\ to \qThrRecallTuned\ and its mean $F_1$ from \qThrFoneHalf\ to
\qThrFoneTuned, with no retraining and no change to the model; on module~\worstRecallModule\ recall
rises from \worstRecallValue\ to \qThrWorstTuned\ at a threshold of \qThrWorstThresh. Every recall
figure in this paper is the quantum model's own; the companion deployment bundle, which selects
the best model per module, is reported separately in the release and its numbers are not mixed
with these. A threshold is
accepted only if its validation precision is at least $1.10$ times the base rate, which rejects the
degenerate low-threshold solutions that maximise $F_1$ by calling almost every record positive.
Two modules have no operating point that clears that bar or no better-than-chance ranking at all,
and we report them as such rather than as deployable.

We record this because ROC-AUC is the metric most commonly reported in this literature, and it is
threshold-free by construction: a model can look strong on ROC-AUC and still miss a large share of
the events it exists to catch at the threshold it is deployed with --- here \qThrRecallMissed\ of
them on average over the \nBinary\ two-class modules, and \worstRecallMissed\ of
\worstRecallPositives\ on module~\worstRecallModule.

\subsection{Independent verification across three software stacks}
The \nQubits-qubit model cannot be checked against a general-purpose simulator, because a
\nQubits-qubit state vector has $2^{\nQubits}$ amplitudes. The circuit definition is therefore
verified on a connected 14-qubit subgraph of the same layout, where a full state vector is
affordable, by building the identical circuit three ways: the light-cone simulator used for
training, a Qiskit circuit, and a PennyLane QNode. At depths \coneDepthOne, \coneDepthTwo\ and
\coneDepthThree-qubit light cones the three agree to $3.4\times10^{-7}$, the residual being the
float32 precision of the trainer against float64 in the other two, which agree with each other to
$5.1\times10^{-15}$. The hand-written automatic-differentiation gradients of the light-cone
simulator agree with PennyLane's independent implementation to $9.6\times10^{-7}$. The Qiskit
circuit and its OpenQASM~3 serialisation round-trip to identical gate counts and identical angles.
All three implementations are generated from one definition, so they cannot drift apart.

\subsection{Depth and the limit of exact simulation}
Exact light-cone simulation is what makes this experiment possible, and it is also what bounds it.
After $L$ entangling layers, $\avg{Z_q}$ depends on the ball of radius $L$ around $q$; on this
layout the largest such ball holds \coneDepthOne, \coneDepthTwo, \coneDepthThree, \coneDepthFour\
and \coneDepthFive\ qubits at $L=1$ to $5$. Taking the cost of the published depth-\circDepth\
model as the unit, exact simulation of all \nQubits\ qubits costs \costDepthOne\ at depth one,
\costDepthThree\ at depth three, \costDepthFour\ at depth four and \costDepthFive\ at depth five.
Depths one to three are therefore within reach of the same method and depth four is at its
practical edge; beyond that, hardware is not an alternative route but the only one. We report this
cost structure because it defines where a depth-scaling study can and cannot be run exactly, and we
note that no trained depth-one or depth-three results are presented here: the generalised
implementation is released and verified against a full state vector at those depths, but the
training runs are future work.

\subsection{Device noise}
\begin{figure}[tb]
\centering\includegraphics[width=\columnwidth]{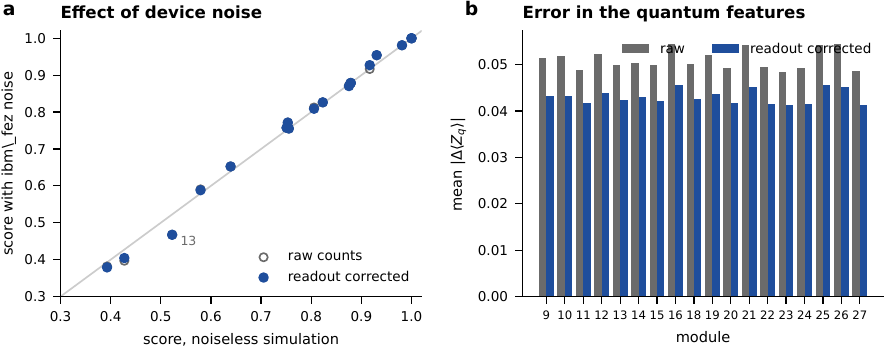}
\caption{\textbf{Simulated device noise.} \textbf{a},~Score on the \hwRecords-record hardware subset with \texttt{ibm\_fez} noise against the noiseless value; the diagonal is equality. \textbf{b},~Mean absolute error of the quantum features per module, before and after readout correction.}
\label{fig:noise}
\end{figure}

Before spending QPU time we evaluated the trained model under a noise model built from the \texttt{ibm\_fez} calibration snapshot: a random Pauli error after every gate (mean two-qubit error \pEdge\% per $R_{ZZ}$, mean single-qubit error \pOne\%), readout error (mean \pRead\%), \shots\ shots and \traj\ noise trajectories, followed by the same readout correction $\avg{Z}/(1-2e_q)$ that is applied to hardware counts\cite{nation2021}. On \hwRecords\ test records per module the qubit expectation values move by \zErrRaw\ on average before and \zErrCorr\ after readout correction, and the mean score moves from \noiseExact\ (noiseless) to \noiseRaw\ (raw counts) and \noiseCorr\ (corrected); the largest single-module drop is \noiseMaxDrop\ on module~\noiseMaxDropMod\ (Fig.~\ref{fig:noise}, Supplementary Table~\ref{si:noise}). The linear heads average over \nQubits\ expectation values, which is why a per-qubit error of a few per cent leaves most predictions unchanged.

\subsection{Hardware}
The hardware evaluation is inference only: the trained angles are fixed and one circuit is run per
record, so this section measures how the trained circuit behaves on a processor, not how it learns.
The job contains \hwCircuits\ circuits (\hwRecords\ test records for each of the \nModules\ modules)
at \shots\ shots, about \hwShotsTotal\ million shots in total. Transpiled against \texttt{ibm\_fez}
with the fixed physical layout, each circuit has depth \hwDepth, \hwTwoQ\ two-qubit gates and
\hwSwap\ SWAP gates; the two $R_{ZZ}$ layers are scheduled in three colour classes of the coupling
graph. Dynamical decoupling and measurement twirling were enabled and no other mitigation was used.
The run was submitted on \hwRunDate\ as job~\hwJob, after a \nModules-circuit pilot
(\hwPilotJob). The runner reads the credentials from environment variables only and stores none.

\subsubsection{Agreement with the exact values}
Each circuit returns \nQubits\ expectation values, \hwValues\ in all. Their correlation with the
exactly simulated values is \hwCorr\ (\hwCorrCorr\ after readout correction), the mean absolute
deviation is \hwMae\ (\hwMaeCorr) and the root-mean-square deviation \hwRmse. Sampling \shots\ shots
accounts for \hwShotMae\ of that deviation, so most of it is device error rather than statistics.
The measured values are contracted towards zero --- a least-squares fit against the exact values has
slope \hwSlope\ (\hwSlopeCorr\ after readout correction) --- which is what depolarising noise
predicts and what the linear heads are least sensitive to. The error is concentrated in a few
qubits: the median qubit has a mean absolute deviation of \hwQubitMedian\ and the worst
\hwQubitMax, and the job-time readout error has median \hwReadoutMedian\% and maximum
\hwReadoutMax\% (Fig.~\ref{fig:hardware}b). No qubit was excluded and no result is reported with any
qubit dropped.

\subsubsection{Scores}
\begin{figure*}[tb]
\centering\includegraphics[width=\textwidth]{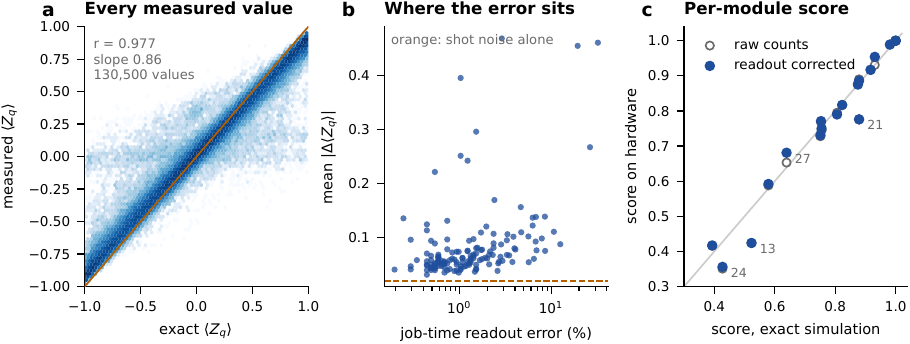}
\caption{\textbf{The circuits on an IBM Heron~r2 processor} (\texttt{ibm\_fez}, job~\hwJob).
\textbf{a},~All \hwValues\ measured expectation values against the exact ones, as a density on a logarithmic colour scale; the orange line is
equality. \textbf{b},~Mean absolute deviation of each of the \nQubits\ qubits against its job-time
readout error; the dashed line is the deviation expected from \shots\ shots alone. \textbf{c},~Score
per module on hardware against the exact simulation of the same \hwRecords\ records.}
\label{fig:hardware}
\end{figure*}

On the same \hwRecords\ records per module the mean score is \hwMeanExact\ from the exact
simulation, \hwMeanRaw\ from the raw counts and \hwMeanCorr\ after readout correction
(Table~\ref{tab:hw}, Fig.~\ref{fig:hardware}c). Fourteen of the \nModules\ modules move by less than
$0.03$; three fall further --- protein secondary structure, livestock disease and battery state of
health, all at $0.07$ to $0.10$ --- and space-debris class rises by $0.04$, which with \hwRecords\
records is within what chance allows. The noise model of the previous subsection predicted
\noiseRaw\ on these records and a feature error of \zErrRaw; the measured values are \hwMeanRaw\ and
\hwMae, so that model was optimistic, as a Pauli model built from a calibration snapshot generally
is.

\subsubsection{What the run shows, and what it does not}
It shows that a \nQubits-qubit trained circuit maps onto the device with no SWAP gates and that its
measured expectation values follow the exact ones closely enough for most per-module scores to
survive. It does not show an advantage of any kind: the circuit is exactly simulable, the hardware
scores are at or below the exact ones, and evaluating a record on the processor is slower and less
accurate than evaluating it as ordinary code, which is what the deployed platform does. It is also
not a hardware \emph{training} result, and \hwRecords\ records per module are too few to compare
modules with each other.

\begin{table}[tb]
\centering\footnotesize
\caption{\textbf{Hardware scores}, on the \hwRecords\ test records per module of job~\hwJob.
\emph{Exact} is the same records scored by exact simulation, so the three columns are comparable
with each other but not with Table~\ref{tab:results}, which uses the full test splits. The last two
columns are the mean absolute deviation of that module's quantum features from the exact values.
With \hwRecords\ records a single module's score carries wide uncertainty; the quantity this table
establishes is the column mean and the feature error, not any one row.}
\label{tab:hw}
\setlength{\tabcolsep}{2.4pt}
\scriptsize
\begin{tabular}{@{}rlccccc@{}}
\toprule
 & & & \multicolumn{2}{c}{Hardware} & \multicolumn{2}{c}{$|\Delta\avg{Z_q}|$} \\
\cmidrule(lr){4-5}\cmidrule(lr){6-7}
\# & Module & Exact & Raw & Corrected & Raw & Corrected \\
\midrule
9 & Fraud Detection & 1.000 & 1.000 & 1.000 & 0.084 & 0.072 \\
10 & Anomaly Detection & 1.000 & 1.000 & 1.000 & 0.089 & 0.076 \\
11 & Pharma Activity Prediction & 0.823 & 0.817 & 0.817 & 0.079 & 0.069 \\
12 & Risk Assessment & 0.806 & 0.795 & 0.790 & 0.087 & 0.075 \\
13 & Protein Folding Prediction & 0.523 & 0.424 & 0.424 & 0.084 & 0.073 \\
14 & Cancer Treatment Personalization & 0.579 & 0.588 & 0.592 & 0.084 & 0.073 \\
15 & Clinical Trial Patient Matching & 0.875 & 0.877 & 0.875 & 0.082 & 0.071 \\
16 & Network Intrusion Detection & 0.931 & 0.931 & 0.954 & 0.093 & 0.079 \\
18 & Credit Default Prediction & 0.879 & 0.890 & 0.886 & 0.085 & 0.073 \\
19 & Supply Chain Disruption Prediction & 0.755 & 0.745 & 0.750 & 0.089 & 0.076 \\
20 & Crop Yield Prediction & 0.753 & 0.768 & 0.771 & 0.081 & 0.071 \\
21 & Livestock Disease Outbreak & 0.879 & 0.776 & 0.776 & 0.093 & 0.080 \\
22 & Equipment Failure Prediction & 0.917 & 0.917 & 0.917 & 0.081 & 0.069 \\
23 & Satellite Orbit Prediction & 0.393 & 0.416 & 0.417 & 0.078 & 0.068 \\
24 & Battery Degradation Prediction & 0.427 & 0.351 & 0.356 & 0.084 & 0.073 \\
25 & Energy Demand Forecasting & 0.981 & 0.989 & 0.989 & 0.090 & 0.077 \\
26 & Algo Trading & 0.751 & 0.728 & 0.731 & 0.094 & 0.080 \\
27 & Space Debris Tracking & 0.639 & 0.653 & 0.681 & 0.081 & 0.070 \\
\midrule \multicolumn{2}{@{}l}{Mean} & 0.773 & 0.759 & 0.763 & 0.085 & 0.074 \\
\bottomrule
\end{tabular}
\end{table}

\section{Related work}
The closest prior work is the benchmarking study of Bowles, Ahmed and Schuld\cite{bowles2024},
which fits many quantum models and classical baselines on common datasets and reports, among other
things, cases in which removing the entangling gates leaves performance unchanged or improves it.
The idea of testing what entanglement contributes is theirs and others'; it is not claimed as new
here. Expressivity arguments for encoded variational models go back to Schuld, Sweke and
Meyer\cite{schuld2021kernel} and the Fourier picture of data encoding, which is the setting of the
proposition above. What this paper adds to that line is narrower and, we think, still useful: one
circuit trained jointly across \nModules\ heterogeneous tasks rather than one circuit per dataset; a
control that isolates the entangling angles from the single-qubit rotations, together with a proof
that the two controls commonly used in this setting are the same function class; exact light-cone
simulation at \nQubits\ qubits integrated into multi-task training; and a measurement of the trained
circuit on hardware. What it does not add is a demonstration of advantage, a new regularisation
mechanism, or evidence that \nQubits\ qubits are better than far fewer.

\section{Discussion}
The experiment was built to ask what the entangling gates of a shared variational circuit contribute
to learning, and the main thing it establishes is how much the answer depends on the control. With
the control that the literature most often uses --- all shared parameters zeroed --- the entangling
gates appear to be worth \vsProdMean\ in mean score, to add fitting capacity, and to help most
where the trained state is most entangled, with a rank correlation of $\rho=\entProdRho$. With a
control that removes the entangling gates and nothing else, the same data say that they are worth
\vsNoEntMean, that they \emph{reduce} training-set fit while improving test score, and that the
correlation with entropy is $\rho=\entNoEntRho$ with an interval spanning zero. Only the first of
those three findings survives in weakened form; the other two reverse. We think the general lesson
is worth more than our particular numbers: an all-zero control confounds entanglement with every
trainable rotation in the circuit, and a result built on it will overstate the quantum part by
roughly the amount by which the two controls differ --- here \rotMean\ of \vsProdMean, with a
larger share of the median (\rotShareMedian) than of the mean (\rotShareMean).

What remains after the correction is a small, direction-consistent, seed-unstable effect:
\vsNoEntWins/\vsNoEntLosses\ modules on the seed mean, with one of three seeds an exact tie. It is
concentrated in the regression modules, it coincides with a smaller train--test gap rather than a
larger one, and nothing we measured predicts where it will appear. A design with more seeds and
more tasks, and a controlled variation of depth and qubit count, would be needed to decide whether
it is real.

The comparison with classical methods is unambiguous in the other direction. Tree ensembles on the
same features are better on average and on several modules by a wide margin, consistent with the
general finding that tree-based methods remain strong on tabular data\cite{grinsztajn2022,shwartzziv2022}
and with benchmarking studies of quantum models on such data\cite{bowles2024}. Since the circuit is
exactly simulable on a laptop, none of this could amount to a computational advantage, and we claim
none.

One methodological point generalises beyond quantum models. Scoring these tasks by ROC-AUC alone,
as the protocol originally did, concealed that the models miss most of the events they exist to
catch at the conventional threshold; recall at 0.5 averages \qThrRecallHalf\ against a mean ROC-AUC
of \meanAucBinary, and choosing the threshold on validation raises it to \qThrRecallTuned\ for
free. A
quantum machine learning result reported on ROC-AUC alone should be read with that in mind.

\section{Limitations}
We list the limitations in the order in which they would change the conclusions, strongest first.

\emph{(i) The hardware run is inference only, on \hwRecords\ records per module.} Every learning
result in this paper comes from exact simulation; the processor was used only to evaluate an
already-trained circuit, so nothing here says how the model would train on hardware, and the
per-module hardware scores of Table~\ref{tab:hw} rest on too few records to be compared with each
other. What the run establishes is the agreement of \hwValues\ expectation values with the exact
ones. The simulated noise study remains evidence about one Pauli model built from a calibration
snapshot, and the measurement shows it to have been optimistic. The run is also a single
calibration window on a single device, with no hardware measurement of the entanglement-free
control, so it cannot say whether the agreement is stable in time or whether the entanglement
survives on the processor in any sense that affects prediction. Repeats across calibration windows,
more records per module, intervals for the hardware-against-simulation comparison, and the control
measured on the same device are what that would need; the raw counts, the job-time readout errors
and the full transpilation settings are released so that the first analysis can be repeated.

\emph{(ii) The entanglement effect is small and not stable across seeds.} Against the
entanglement-free control the full model wins on \vsNoEntWins\ of \nModules\ modules on the seed
mean (sign $P=\vsNoEntPSign$, Wilcoxon $P=\vsNoEntPWilcoxon$), but the three individual seeds give
\vsNoEntSeedZeroWins/\vsNoEntSeedZeroLosses, \vsNoEntSeedOneWins/\vsNoEntSeedOneLosses\ and
\vsNoEntSeedTwoWins/\vsNoEntSeedTwoLosses, with mean differences of \vsNoEntSeedZeroMean,
\vsNoEntSeedOneMean\ and \vsNoEntSeedTwoMean: the third seed is a tie in wins and losses and a
reversal in the mean. The seed spread of the control's own mean score (\sdNoEnt) is more than three
times the full model's (\sdQ). With the seed as the unit of replication the 95\% interval for the
pooled difference is \vsNoEntSeedCi, which contains zero. Three seeds cannot settle an effect of
\vsNoEntMean\ and we do not claim they do; a design with 10--20 paired runs, repeated over
independently drawn splits, with intervals for the paired differences, with the dependence between
tasks induced by the shared circuit accounted for, and with confirmatory and exploratory
comparisons separated, is what the question needs. Everything reported here about the entangling
layers should be read as preliminary evidence from three runs.

\emph{(iii) Split protocols differ between modules and leakage is possible in several of them.} Group splits are used on \nGroupSplit\ modules and chronological splits on \nTemporalSplit; the remaining \nRandomSplit\ use random record splits (Supplementary Table~\ref{si:protocol}). Where records of one physical object, region or episode occur more than once in a dataset --- satellite orbit propagation, space-debris class, crop yield, supply-chain disruption, equipment failure --- a random split can place correlated records on both sides of it, and the reported score is then optimistic about a genuinely new object rather than wrong about the one in the data. Module~24 shows the size of the effect directly: with a split by battery cell, the validation and test cells give $R^2$ of $-0.109$ and $0.458$ for the same model, so a single group's score is not a reliable estimate of the module's accuracy. We therefore regard the per-module numbers of the \nRandomSplit\ randomly split modules as upper bounds for deployment on unseen objects, and group-aware re-splitting is the first item of the planned revision. That revision has to be specific: deduplicate before splitting on module~16; split by cell line and by compound on the drug-sensitivity module; split by satellite identifier on the orbit and debris modules; group by region or split chronologically on crop yield; group by product or route on supply-chain disruption; hold out whole cells on battery degradation; and evaluate the two energy and trading series chronologically with an explicit leakage check. Both the quantum model and every classical baseline have to be refitted on the new splits before any of the per-module numbers here can be read as estimates for unseen objects, and we have not done that.

\emph{(iv) Module~16 inherits the duplicate records of KDD~Cup~99.} That dataset is known to
repeat connection records\cite{tavallaee2009}. Under the random split used here, \dupRows\ of the
\dupTest\ test records of module~16 are identical, field for field, to a record in its own training
split (\dupShare\%), almost all of them denial-of-service records (\dupDoS\ of \dupDoSTotal, against
\dupNormal\ of the normal records). Its macro-$F_1$ of $0.985$ is therefore an overestimate of what
the module would reach on genuinely unseen traffic. It is an overestimate for the quantum model and
for all four baselines alike, since every model is fitted and scored on the same split. We
previously added that the comparisons the paper draws are therefore unaffected. That does not
follow and we withdraw it: duplicated records reward a model that memorises more than one that
smooths, so model families can exploit them to different degrees, and whether they do so here is an
empirical question we have not tested. What remains is that the absolute figure would otherwise be
read as a detection rate on new traffic, which it is not. A deduplicated re-split belongs with the group-aware re-splitting of
(iii).

\emph{(v) The capacity claim of the earlier version was an artefact of the control.} Against
the fixed-cosine control the entangling layers appeared to add fitting capacity of which about half
reached held-out data. Against the entanglement-free control they add none: the control fits the
training splits better (\capNoEntTrain\ against \capQTrain) and generalises worse (\capNoEntTest\
against \capQTest). We now describe the layers as being associated with a smaller train--test gap on this data. We do
not claim a regularisation mechanism: the full circuit contains the control as the special case
$\phi=0$, so it cannot have less capacity, and optimisation effects are an untested alternative
explanation. The description rests on three splits of \nModules\ modules at one depth and one qubit
count.

\emph{(vi) The entropy--gain correlation is withdrawn.} Against the fixed-cosine control it is
$\rho=\entProdRho$; against the entanglement-free control it is $\rho=\entNoEntRho$ with a bootstrap
interval of \entNoEntCi\ and per-seed values of \entNoEntSeedZeroRho, \entNoEntSeedOneRho\ and
\entNoEntSeedTwoRho. The earlier version reported the former and proposed it as a diagnostic. We
withdraw that proposal. This does not establish that no such relationship exists --- only that this
experiment provides no evidence for one.

\emph{(vii) The classical baselines are untuned.} All four use scikit-learn defaults, whereas the quantum model was trained and selected on a validation split. Tuned tree ensembles and gradient-boosting libraries not tested here --- XGBoost, CatBoost, LightGBM, a tuned multilayer perceptron --- would very likely score higher, which widens rather than narrows the gap reported in Table~\ref{tab:results}; the direction of this bias is against the quantum model, so it does not threaten the paper's negative conclusion about advantage. Three further baselines are missing in the other direction, and they matter for what the circuit contributes rather than for advantage: a classical sinusoidal feature network with the same encoder and head as the quantum model, a classical model restricted to the same locality as the light cone, and baselines matched to the quantum model on parameter count and on compute budget. All baselines here also use the shared principal-component features; strong classical models given each dataset's original preprocessed features would be a separate and fairer comparison. The \emph{best of four} reference is additionally selected on the test set and is reported as a deliberately favourable envelope, not as an unbiased baseline.

\emph{(viii) Joint training is not compared against independent training.} The circuit is shared
across all \nModules\ modules, but we do not fit one circuit per module, so nothing here says
whether sharing helps, hurts or is neutral, nor whether the shared circuit carries task-independent
structure. The comparison needs four configurations --- independent quantum models per task, the
joint quantum model, the joint entanglement-free model and a joint classical model with a shared
non-linear feature map --- and a leave-one-task-out test of whether the trained circuit transfers
to a task it never saw. None of these was run.

\emph{(ix) The pooled mean mixes metrics.} ROC-AUC, macro-$F_1$ and $R^2$ are averaged in the summary figure of \meanQseed; see Methods and Table~\ref{tab:metric} for the per-metric values on which the conclusions actually rest.

\emph{(x) Data and scale.} Each module is trained on at most \capTrain\ records; with full datasets the ranking between methods may change. The datasets are public benchmarks chosen to match each module's task, not data from the deployment setting, and for several modules no exactly matching public data exists, so the chosen dataset is the closest available proxy.

\emph{(xi) The circuit is shallow and classically simulable by construction.} Nothing here speaks to deeper circuits, where neither the light-cone simulation nor this trainability analysis would apply, and no claim of quantum advantage is made or implied anywhere in this work. We have also not varied the number of qubits or the number of entangling layers, so the paper does not establish that \nQubits\ qubits are necessary for anything reported here, and the qubit count should not be read as a measure of the model's complexity: every measured observable depends on at most \circMaxLightConeQubits\ qubits, so the circuit is \nQubits\ nearly independent small models rather than one \nQubits-qubit model. A controlled scaling study --- qubit counts of 8, 16, 32, 64 and \nQubits, entangling depths of 0, 1, 2 and 3, training-set sizes from 500 upward, each with training time, memory, parameter count and inference time recorded --- is the second item of the planned revision and the one most likely to change how the architecture should be described.

\emph{(xii) The thresholds are tuned, not validated in deployment.} The thresholds reported in
Results are chosen on the validation split of the same public datasets. They are not calibrated to
any cost of a miss against a cost of a false alarm, and they are not evidence that the modules would
behave this way on data from a deployment setting. The two modules reported as having no usable
operating point are blocked on the strength of validation evidence alone.

\emph{(xiii) Three seeds.} Seed-to-seed variation of the pooled mean is small (\sdQseed), but three runs give a poor estimate of the variance of a per-module difference, which is why the per-seed table is reported in full rather than summarised.

\section{Methods}

\subsubsection{Datasets and preprocessing}
The \nModules\ datasets are listed in Table~\ref{tab:data}; \texttt{scripts/download\_data.py} fetches them from OpenML\cite{openml} and from Kaggle's public download endpoint, and no raw data is redistributed. Numeric columns are median-imputed and standardised, categorical columns one-hot encoded with infrequent levels grouped, and the free-text column of module~15 is turned into TF-IDF features reduced by a truncated SVD. The combined representation is projected by PCA to at most \dMax\ dimensions and standardised again; every transform is fitted on the training split only, and the dimension $d$ of the final input ranges from \dMin\ to \dMax. Regression targets are standardised using training-split statistics, and reported RMSE values are converted back to the original units. Modules~25 and~26 are split chronologically with the training part ending where the validation part begins; modules~13 and~24 are split by protein and by battery cell. Class-imbalanced sources are sub-sampled as stated in Table~\ref{tab:data}'s source column and in \texttt{kqm\_qml/data.py}.

\subsubsection{Circuit and simulation}
The \nQubits\ physical qubits and \nEdges\ couplings are those of the layout used in earlier work on the same device family, stored in \texttt{kqm\_qml/layout\_heron\_r2\_145q.json}. For a measured qubit $q$ the cone is $S_2(q)$, the set of qubits within graph distance two; the state on $S_2(q)$ is built directly from the encoding angles, the $R_{ZZ}$ phases inside the cone are applied as a diagonal factor, and the single-qubit gates on $S_1(q)$ and on $q$ are applied as $2\times2$ contractions. Gates outside the cone cancel in the expectation value, so the result is exact. The implementation is vectorised over records and differentiable, giving exact gradients; the parameter-shift check uses $\pi/2$ shifts, which are exact for the generators used here.

\subsubsection{Training protocol}
Shared parameters are initialised as $\mathcal{N}(0,0.5^2)$, encoder weights as $\mathcal{N}(0,(0.6/\sqrt{d})^2)$ with zero bias, so that the initial angles are centred on $\pi/2$, where $\partial\avg{Z}/\partial\theta$ is largest. Losses are binary cross-entropy, cross-entropy and mean squared error. Each epoch enumerates all mini-batches of all modules and shuffles their order, so that the shared circuit sees interleaved gradients from every task. The selection criterion is the mean validation score over modules, each module contributing its own metric. Training uses PyTorch\cite{paszke2019} on two CPU cores.

\subsubsection{Ablations}
The \emph{product} ablation sets the shared parameters to zero and freezes them; the forward pass then returns $\cos\theta_q$ exactly, which is verified in the test suite. The \emph{frozen random} ablation keeps the random initialisation and freezes it. Encoders and heads are trained in both, with the same schedule, so the three variants differ only in the shared circuit.

\subsubsection{Classical baselines}
Logistic regression (ridge regression for regression targets), a random forest of 300 trees, histogram gradient boosting and a two-layer perceptron (128--64, early stopping), all from scikit-learn\cite{pedregosa2011} with default hyper-parameters, are fitted on the same encoded training features and evaluated on the same test records.

\subsubsection{Metrics and statistics}
Binary modules are scored by ROC-AUC, multi-class modules by macro-$F_1$ and regression modules by $R^2$. These are different quantities on different scales, and $R^2$ is unbounded below, so the cross-module mean of the three is not a calibrated performance measure. We use it only as an exploratory summary of a model over the whole set of modules, always alongside the per-metric means of Table~\ref{tab:metric} and the per-module scores of Table~\ref{tab:results}; no inference in this paper rests on the pooled mean alone, and the paired tests operate on per-module scores, never on the pooled value.

\emph{The two controls.} The \emph{fixed-cosine} control sets all \nShared\ shared parameters
to zero and freezes them, so $z_q=\cos\theta_q$. The \emph{entanglement-free} control sets only the
$2\times\circCouplings$ entangling angles $\phi^{(\ell)}_e$ to zero and freezes those, leaving the
$3\times\nQubits$ single-qubit angles trainable; its expectation values are then computed in closed
form from the composition of the per-qubit rotations, which the test suite checks against the full
light-cone simulator with the entangling angles zeroed. Both controls keep encoder and head
parameter counts, the optimiser, the schedule and the seeds unchanged, so a difference between the
full model and either control is a difference in the circuit alone.

\emph{Metrics.} For every module, variant and seed we record the model-selection score (ROC-AUC,
macro-$F_1$ or $R^2$, unchanged from version~1.0) together with accuracy, balanced accuracy,
precision, recall, specificity, $F_1$, Matthews correlation, average precision and the four
confusion counts for two-class modules; accuracy, macro and weighted $F_1$ and macro precision and
recall for multi-class modules; and $R^2$, RMSE and MAE for regression. The released script
recomputes these from the stored test predictions and fails if any metric that existed in
version~1.0 differs from its stored value.

\emph{Threshold selection.} Thresholds are chosen on the validation split only. For each two-class
module we search the validation score grid for the threshold maximising $F_1$, subject to the
constraint that its validation precision is at least $1.10$ times the base rate; thresholds that
fail the constraint are discarded, which excludes the degenerate low-threshold solutions that
maximise $F_1$ by calling nearly every record positive. A second threshold, the lowest reaching
recall $\ge\depRecallTarget$ under the same constraint, is recorded as an alternative operating
point. Test scores at both thresholds are reported, and no threshold is selected using test data.

\emph{One definition of a paired comparison.} Every paired comparison reported here --- in the abstract, in the text and in Table~\ref{tab:paired} --- uses the same unit: the per-module test score of the quantum model averaged over the \nSeeds\ training seeds, paired against the comparator across the \nModules\ modules. Comparators that exist in one fit only (the four classical models, the frozen random circuit) enter with that single value. Because averaging over seeds removes part of the training noise before the test is applied, this definition is more favourable to the quantum model than a single-seed comparison; we therefore also report each seed separately in Supplementary Table~\ref{si:seedpaired} and treat the seed-mean result as a noise-reduced summary of three correlated experiments, not as independent confirmation of any one of them. In version~2.0 the primary comparison is the quantum model against the entanglement-free
control; the fixed-cosine control of version~1.1 is retained and reported alongside it so that the
two can be compared directly, and the others are reported for context.

The tests are the paired sign test and the Wilcoxon signed-rank test\cite{wilcoxon1945} on the \nModules\ paired scores, both distribution-free. $P$ values are not corrected for multiplicity, and with \nModules\ pairs neither test can reach small $P$ values: the two-sided sign test attains at best $P=7.6\times10^{-6}$, so the resolution of these designs is limited by the number of modules, not by the number of records. Per-module 95\% intervals come from 2{,}000 bootstrap resamples of the test records of seed~0; they propagate test-set uncertainty but not training variability, which is reported separately as the spread over seeds.

\emph{Entropy and gain.} The association between the entanglement entropy of a trained state and the gain of that state's model over the ablation is Spearman's $\rho$ over the \nModules\ modules, computed separately for each seed and on the seed means. Its uncertainty is a percentile interval from \entBoot\ bootstrap resamples of the modules. Because entropy and gain are read from the same trained model, we also report partial Spearman correlations in which the rank effect of a third variable --- training-set size, input dimension, or the score of the control as a proxy for task difficulty --- is removed from both by rank regression, with $\mathrm{df}=\entPartDf$.

\subsubsection{Noise model}
Error rates are read from the \texttt{ibm\_fez} calibration snapshot distributed with Qiskit. After each physical single-qubit rotation a random Pauli error is applied with the calibrated probability, after each $R_{ZZ}$ (two native two-qubit gates) one of the 15 non-identity two-qubit Paulis, and measurement flips each bit with the calibrated readout error; $R_Z$ is virtual and noiseless. Expectation values are averaged over \traj\ trajectories and then sampled with \shots\ shots, so both coherent loss of signal and shot noise are present.

\subsubsection{Reproducibility}
Table~\ref{tab:repro} maps every reported quantity to the script that produces it. All numbers in the text, tables and figures are generated by \texttt{scripts/make\_paper\_tables.py} into \texttt{paper/numbers.tex}; none is typed by hand. Package versions are pinned in \texttt{requirements.txt}, seeds are fixed, and a SHA-256 manifest covers every released file.

\begin{table}[tb]
\centering\footnotesize
\caption{\textbf{Reproducibility map.}}
\label{tab:repro}
\setlength{\tabcolsep}{4pt}
\begin{tabularx}{\columnwidth}{@{}lX@{}}
\toprule
Script & Produces \\
\midrule
\texttt{download\_data.py} & raw datasets from OpenML and Kaggle \\
\texttt{train\_all.py} & weights, histories, test metrics and predictions for the three variants (\texttt{KQM\_SEED} selects the seed) \\
\texttt{run\_baselines.py} & classical baseline metrics and predictions \\
\texttt{analyze\_results.py} & bootstrap intervals, paired tests, per-module CSV, Figs.~\ref{fig:modules},~\ref{fig:ablation}a \\
\texttt{representation\_analysis.py} & entanglement entropy, feature participation ratio, Fig.~\ref{fig:ablation}b \\
\texttt{simulate\_noise.py} & noise study, Fig.~\ref{fig:noise}, Table~\ref{si:noise} \\
\texttt{make\_hardware\_subset.py} & encoding angles and trained parameters for the hardware job \\
\texttt{run\_hardware\_qml.py} & transpilation, submission and retrieval of job~\hwJob \\
\texttt{analyze\_hardware\_qml.py} & measured $\avg{Z_q}$, their agreement with the exact values, Table~\ref{tab:hw}, Fig.~\ref{fig:hardware} \\
\texttt{revision\_analysis.py} & split scores, paired tests under one definition, per-metric breakdown, entropy controls (\texttt{revision\_stats.json}, Tables~\ref{tab:metric},~\ref{tab:capacity},~\ref{si:seedpaired},~\ref{si:splitscores}--\ref{si:entseed},~\ref{si:perseed}) \\
\texttt{make\_paper\_tables.py} & \texttt{numbers.tex} and all table rows \\
\texttt{make\_paper\_figures.py} & Figs.~\ref{fig:model}--\ref{fig:noise} \\
\bottomrule
\end{tabularx}
\end{table}

\section*{Data and code availability}
The release package contains the Python package, all scripts, the trained weights of every variant and seed, training histories, per-module test metrics and predictions for every seed, the split scores of Table~\ref{tab:capacity}, the bootstrap and paired-test outputs, the entanglement analysis for each seed, the noise study, the hardware job with the measured counts of job~\hwJob\ and its job-time readout
errors, and the unit tests, with a SHA-256 manifest over every file. The version~2.2 corrections were recomputed from the stored per-seed scores and
the raw hardware counts with scripts written independently of the original pipeline
(\texttt{audit.py} for every ablation statistic and interval, \texttt{prop.py} for the
single-qubit identity, \texttt{mktab.py} for the regenerated supplementary tables), and those
scripts are released with the package so that each corrected number can be reproduced without
rerunning any training. Raw datasets are not redistributed; \texttt{scripts/download\_data.py} fetches them from
their public sources, Table~\ref{tab:prov} gives the repository and identifier of each, and
\texttt{export/DATA\_SOURCES.md} gives a resolvable URL for every one. The package also contains
the circuit exported to Qiskit (QPY, with the \nQubits\ encoding angles left free for hardware) and
to OpenQASM~3, a PennyLane reference implementation with a PyTorch bridge, the cross-stack
equivalence tests of Results, and the complete metric table of \nMetricRows\ rows. At the time of posting the package accompanies this preprint as an archive with a SHA-256
manifest rather than as a public repository: a versioned deposit with a DOI and an open-source
licence is in preparation, and until it exists the archive is available from the authors on
request. We state this plainly because the abstract's word ``release'' should not be read as a
claim of open-repository availability that is not yet true. Readers reproducing the analysis should note that \texttt{v2\_analysis.py},
\texttt{full\_metrics.py}, \texttt{make\_paper\_tables.py} and \texttt{make\_v2\_numbers.py}
regenerate every number in this manuscript from the stored models and metrics without retraining;
no number in the text is typed by hand.

\section*{Author contributions}
H.B. conceived the study, designed and implemented the circuit, the encoders and the training
procedure, ran the simulations, the classical baselines and the hardware job, performed the
analysis and wrote the manuscript. M.M.H.S. contributed to the architecture of the system in
which the model is deployed. N.M. was the lead reviewer: he reviewed the method, the controls and
the results, checked the manuscript against the released numbers, and raised points that changed
the text. M.H. was responsible for project administration and team management. The scientific
claims, and any error in them, are H.B.'s responsibility as lead author. All four authors agreed
to be named and to the submission of this manuscript.

\section*{Competing interests}
The authors are affiliated with Sonicium Quantum Lab Ltd., which develops the deployment platform in which these modules are used. H.B. is its founder and chairman. No external funding supported this work.

\section*{Supplementary information}
\setcounter{table}{0}
\renewcommand{\thetable}{S\arabic{table}}

\begin{table*}[tb]
\centering\footnotesize
\caption{\textbf{Per-module intervals.} Quantum score (seed~0) with its 95\% bootstrap interval from 2{,}000 resamples of the test records, the best classical model on that module, and the difference from it with the same interval. The last two columns give the seed-mean difference from each ablation control, from the per-seed scores of Table~\ref{si:perseed}; record-level intervals are not given for them because the released prediction files do not carry the test labels needed to resample a paired difference, and the interval for the pooled difference from the entanglement-free control (\vsNoEntCi) is reported in the text. In version~2.1 and earlier this table's caption named the entanglement-free control while its values were those of the fixed-cosine control.}
\label{si:intervals}
\setlength{\tabcolsep}{4pt}
\begin{tabular}{@{}rlcccccccc@{}}
\toprule
\# & Module & Quantum & 95\% CI & Best cl. & Model & $\Delta$ vs best & 95\% CI & $\Delta$ vs no ent. & $\Delta$ vs fixed cos. \\
\midrule
9 & Fraud Detection & 0.967 & [0.938, 0.990] & 0.973 & GB & -0.006 & [-0.030, +0.017] & +0.005 & +0.012 \\
10 & Anomaly Detection & 0.999 & [0.998, 1.000] & 1.000 & RF & -0.001 & [-0.002, +0.000] & +0.000 & +0.001 \\
11 & Pharma Activity Prediction & 0.829 & [0.792, 0.864] & 0.852 & RF & -0.023 & [-0.047, +0.002] & +0.009 & +0.030 \\
12 & Risk Assessment & 0.812 & [0.749, 0.873] & 0.812 & Lin. & +0.001 & [-0.018, +0.019] & -0.003 & +0.003 \\
13 & Protein Folding Prediction & 0.460 & [0.411, 0.505] & 0.444 & MLP & +0.016 & [-0.030, +0.063] & +0.015 & +0.001 \\
14 & Cancer Treatment Personalization & 0.412 & [0.303, 0.510] & 0.440 & RF & -0.028 & [-0.066, +0.013] & +0.009 & +0.021 \\
15 & Clinical Trial Patient Matching & 0.816 & [0.781, 0.853] & 0.813 & MLP & +0.003 & [-0.011, +0.018] & +0.004 & +0.018 \\
16 & Network Intrusion Detection & 0.984 & [0.971, 0.994] & 0.982 & GB & +0.002 & [-0.000, +0.006] & +0.003 & +0.001 \\
18 & Credit Default Prediction & 0.731 & [0.674, 0.783] & 0.716 & MLP & +0.016 & [-0.019, +0.051] & +0.011 & +0.008 \\
19 & Supply Chain Disruption Prediction & 0.754 & [0.711, 0.794] & 0.770 & Lin. & -0.016 & [-0.045, +0.011] & +0.007 & +0.002 \\
20 & Crop Yield Prediction & 0.792 & [0.737, 0.836] & 0.902 & RF & -0.110 & [-0.153, -0.076] & -0.003 & +0.021 \\
21 & Livestock Disease Outbreak & 0.749 & [0.698, 0.797] & 0.817 & GB & -0.069 & [-0.116, -0.020] & -0.002 & -0.002 \\
22 & Equipment Failure Prediction & 0.955 & [0.917, 0.983] & 0.977 & RF & -0.022 & [-0.064, +0.018] & -0.001 & +0.016 \\
23 & Satellite Orbit Prediction & 0.367 & [0.291, 0.435] & 0.436 & RF & -0.069 & [-0.111, -0.026] & +0.027 & +0.053 \\
24 & Battery Degradation Prediction & 0.446 & [0.395, 0.490] & 0.805 & MLP & -0.358 & [-0.394, -0.329] & +0.055 & +0.075 \\
25 & Energy Demand Forecasting & 0.722 & [0.672, 0.770] & 0.752 & Lin. & -0.029 & [-0.055, -0.004] & +0.020 & -0.003 \\
26 & Algo Trading & 0.601 & [0.552, 0.649] & 0.728 & Lin. & -0.127 & [-0.170, -0.084] & +0.020 & -0.052 \\
27 & Space Debris Tracking & 0.738 & [0.663, 0.804] & 0.927 & RF & -0.189 & [-0.266, -0.115] & +0.020 & +0.023 \\
\bottomrule
\end{tabular}
\end{table*}

\begin{table*}[tb]
\centering\footnotesize
\caption{\textbf{Entanglement and feature geometry of the trained states}, measured on \entRecords\ test records per module. $S$ is the single-qubit von Neumann entropy in bits; \% $>$ 0.5 is the fraction of qubits whose mean entropy exceeds half a bit; the participation ratio is that of the singular values of the \nQubits-dimensional feature matrix; the last column is the seed-averaged gain over the no-entanglement ablation.}
\label{si:ent}
\setlength{\tabcolsep}{4pt}
\begin{tabular}{@{}rlccccccc@{}}
\toprule
\# & Module & mean $S$ & max $S$ & \% $>$ 0.5 & PR quantum & PR no ent. & gain \\
\midrule
9 & Fraud Detection & 0.517 & 1.000 & 61 & 12.0 & 12.2 & +0.005 \\
10 & Anomaly Detection & 0.515 & 1.000 & 60 & 4.1 & 2.9 & +0.000 \\
11 & Pharma Activity Prediction & 0.551 & 1.000 & 66 & 14.4 & 11.7 & +0.009 \\
12 & Risk Assessment & 0.478 & 1.000 & 60 & 16.1 & 16.0 & -0.003 \\
13 & Protein Folding Prediction & 0.511 & 0.999 & 60 & 22.4 & 16.7 & +0.015 \\
14 & Cancer Treatment Personalization & 0.508 & 1.000 & 63 & 18.5 & 16.7 & +0.009 \\
15 & Clinical Trial Patient Matching & 0.508 & 1.000 & 63 & 15.4 & 9.8 & +0.004 \\
16 & Network Intrusion Detection & 0.446 & 1.000 & 51 & 7.4 & 7.4 & +0.003 \\
18 & Credit Default Prediction & 0.495 & 1.000 & 59 & 7.3 & 7.3 & +0.011 \\
19 & Supply Chain Disruption Prediction & 0.456 & 1.000 & 57 & 19.0 & 14.1 & +0.007 \\
20 & Crop Yield Prediction & 0.532 & 0.999 & 64 & 12.1 & 12.1 & -0.003 \\
21 & Livestock Disease Outbreak & 0.428 & 1.000 & 46 & 8.1 & 6.8 & -0.002 \\
22 & Equipment Failure Prediction & 0.497 & 1.000 & 56 & 6.1 & 4.8 & -0.001 \\
23 & Satellite Orbit Prediction & 0.553 & 1.000 & 66 & 8.9 & 6.7 & +0.027 \\
24 & Battery Degradation Prediction & 0.526 & 1.000 & 58 & 2.9 & 2.2 & +0.055 \\
25 & Energy Demand Forecasting & 0.457 & 1.000 & 46 & 3.2 & 2.6 & +0.020 \\
26 & Algo Trading & 0.376 & 1.000 & 29 & 8.9 & 7.7 & +0.020 \\
27 & Space Debris Tracking & 0.534 & 1.000 & 62 & 5.5 & 5.3 & +0.020 \\
\bottomrule
\end{tabular}
\end{table*}

\begin{table*}[tb]
\centering\footnotesize
\caption{\textbf{Simulated \texttt{ibm\_fez} noise} on the \hwRecords-record hardware subset per module: score without noise, with noise, and with noise plus readout correction, and the mean absolute error of the quantum features. With \hwRecords\ records the scores themselves carry wide uncertainty; the comparison of interest is noiseless against noisy on the same records.}
\label{si:noise}
\setlength{\tabcolsep}{4pt}
\begin{tabular}{@{}rlccccc@{}}
\toprule
\# & Module & Noiseless & Noisy & Noisy + corr. & $|\Delta\avg{Z}|$ raw & $|\Delta\avg{Z}|$ corr. \\
\midrule
9 & Fraud Detection & 1.000 & 1.000 & 1.000 & 0.051 & 0.043 \\
10 & Anomaly Detection & 1.000 & 1.000 & 1.000 & 0.052 & 0.043 \\
11 & Pharma Activity Prediction & 0.823 & 0.826 & 0.826 & 0.049 & 0.042 \\
12 & Risk Assessment & 0.806 & 0.812 & 0.809 & 0.052 & 0.044 \\
13 & Protein Folding Prediction & 0.523 & 0.467 & 0.467 & 0.050 & 0.042 \\
14 & Cancer Treatment Personalization & 0.579 & 0.590 & 0.588 & 0.050 & 0.043 \\
15 & Clinical Trial Patient Matching & 0.875 & 0.872 & 0.870 & 0.050 & 0.042 \\
16 & Network Intrusion Detection & 0.931 & 0.954 & 0.954 & 0.054 & 0.046 \\
18 & Credit Default Prediction & 0.879 & 0.879 & 0.879 & 0.050 & 0.043 \\
19 & Supply Chain Disruption Prediction & 0.755 & 0.755 & 0.755 & 0.052 & 0.044 \\
20 & Crop Yield Prediction & 0.753 & 0.771 & 0.772 & 0.049 & 0.042 \\
21 & Livestock Disease Outbreak & 0.879 & 0.879 & 0.879 & 0.054 & 0.045 \\
22 & Equipment Failure Prediction & 0.917 & 0.917 & 0.927 & 0.049 & 0.042 \\
23 & Satellite Orbit Prediction & 0.393 & 0.382 & 0.379 & 0.049 & 0.041 \\
24 & Battery Degradation Prediction & 0.427 & 0.397 & 0.404 & 0.049 & 0.041 \\
25 & Energy Demand Forecasting & 0.981 & 0.981 & 0.981 & 0.054 & 0.046 \\
26 & Algo Trading & 0.751 & 0.757 & 0.757 & 0.055 & 0.045 \\
27 & Space Debris Tracking & 0.639 & 0.653 & 0.653 & 0.049 & 0.041 \\
\bottomrule
\end{tabular}
\end{table*}

\begin{table*}[tb]
\centering\footnotesize
\caption{\textbf{Paired ablation comparisons, seed by seed.} The same tests as Table~\ref{tab:paired} applied to each training seed separately, and to the seed-averaged scores used in the main text, with the mean per-module difference added. Against the entanglement-free control, seed~2 is an exact tie in wins and losses and \emph{negative} in the mean (\vsNoEntSeedTwoMean), so neither the size nor the direction of the effect is stable across seeds. Earlier versions of this caption said the direction was the same in every seed; that was true of the median and not of the mean, and it is corrected here.}
\label{si:seedpaired}
\setlength{\tabcolsep}{5pt}
\begin{tabular}{@{}llccccc@{}}
\toprule
Reference & Seed & W/L/T & Mean & Median & $P_{\text{sign}}$ & $P_{\text{Wilcoxon}}$ \\
\midrule
No entangling gates (entangling angles frozen) & 0 & 14/4/0 & +0.0234 & +0.009 & 0.031 & 0.004 \\
 & 1 & 16/2/0 & +0.0144 & +0.008 & 0.001 & 0.002 \\
 & 2 & 9/9/0 & -0.0053 & +0.001 & 1.000 & 0.702 \\
 & mean & 14/4/0 & +0.0108 & +0.008 & 0.031 & 0.001 \\
Fixed cosine (all shared parameters zero) & 0 & 12/5/1 & +0.0152 & +0.013 & 0.143 & 0.093 \\
 & 1 & 14/3/1 & +0.0146 & +0.013 & 0.013 & 0.004 \\
 & 2 & 12/6/0 & +0.0081 & +0.005 & 0.238 & 0.325 \\
 & mean & 15/3/0 & +0.0127 & +0.010 & 0.008 & 0.009 \\
\bottomrule
\end{tabular}
\end{table*}

\begin{table*}[tb]
\centering\footnotesize
\caption{\textbf{Training, validation and test score per module}, averaged over the \nSeeds\ seeds, for the quantum model and for the no-entanglement ablation, with the train--test gap of each. The validation column is the quantity on which early stopping selected the model, so it is optimistically biased for neither variant but is not an independent estimate. Module~24 illustrates the spread between held-out groups under a group split.}
\label{si:splitscores}
\setlength{\tabcolsep}{4pt}
\begin{tabular}{@{}rlcccccccc@{}}
\toprule
 & & \multicolumn{4}{c}{Quantum} & \multicolumn{3}{c}{No entangling gates} \\
\cmidrule(lr){3-6}\cmidrule(lr){7-9}
\# & Module & Train & Val. & Test & Gap & Train & Test & Gap \\
\midrule
9 & Fraud Detection & 0.996 & 0.977 & 0.965 & +0.031 & 0.997 & 0.961 & +0.036 \\
10 & Anomaly Detection & 0.996 & 0.998 & 0.999 & -0.003 & 0.997 & 0.999 & -0.002 \\
11 & Pharma Activity Prediction & 0.865 & 0.807 & 0.829 & +0.037 & 0.885 & 0.820 & +0.065 \\
12 & Risk Assessment & 0.884 & 0.736 & 0.810 & +0.074 & 0.914 & 0.813 & +0.102 \\
13 & Protein Folding Prediction & 0.629 & 0.442 & 0.458 & +0.171 & 0.714 & 0.444 & +0.271 \\
14 & Cancer Treatment Personalization & 0.591 & 0.493 & 0.424 & +0.167 & 0.590 & 0.415 & +0.175 \\
15 & Clinical Trial Patient Matching & 0.901 & 0.870 & 0.813 & +0.088 & 0.918 & 0.809 & +0.109 \\
16 & Network Intrusion Detection & 0.996 & 0.989 & 0.985 & +0.011 & 0.996 & 0.983 & +0.014 \\
18 & Credit Default Prediction & 0.805 & 0.769 & 0.729 & +0.076 & 0.813 & 0.718 & +0.094 \\
19 & Supply Chain Disruption Prediction & 0.849 & 0.732 & 0.758 & +0.091 & 0.878 & 0.751 & +0.127 \\
20 & Crop Yield Prediction & 0.826 & 0.846 & 0.793 & +0.034 & 0.832 & 0.796 & +0.036 \\
21 & Livestock Disease Outbreak & 0.811 & 0.727 & 0.749 & +0.062 & 0.845 & 0.751 & +0.094 \\
22 & Equipment Failure Prediction & 0.961 & 0.932 & 0.956 & +0.005 & 0.966 & 0.957 & +0.009 \\
23 & Satellite Orbit Prediction & 0.328 & 0.306 & 0.339 & -0.012 & 0.310 & 0.313 & -0.003 \\
24 & Battery Degradation Prediction & 0.844 & -0.109 & 0.458 & +0.385 & 0.853 & 0.403 & +0.450 \\
25 & Energy Demand Forecasting & 0.966 & 0.813 & 0.726 & +0.241 & 0.969 & 0.706 & +0.262 \\
26 & Algo Trading & 0.663 & 0.530 & 0.601 & +0.063 & 0.671 & 0.580 & +0.091 \\
27 & Space Debris Tracking & 0.774 & 0.777 & 0.741 & +0.033 & 0.783 & 0.721 & +0.062 \\
\bottomrule
\end{tabular}
\end{table*}

\begin{table*}[tb]
\centering\footnotesize
\caption{\textbf{Split protocol per module.} \emph{group}: records are partitioned by protein (module~13) or by battery cell (module~24), so no group appears in two splits. \emph{temporal}: the split is chronological. \emph{random}: records are assigned at random. The \nRandomSplit\ randomly split modules are the ones for which repeated records of the same physical object could place correlated rows on both sides of the split; their scores should be read as upper bounds for a genuinely new object. $d$ is the input dimension after the principal-component projection.}
\label{si:protocol}
\setlength{\tabcolsep}{5pt}
\begin{tabular}{@{}rlclcr@{}}
\toprule
\# & Module & Split & $d$ & Type & Train \\
\midrule
9 & Fraud Detection & random & 29 & 2-class & 2{,}000 \\
10 & Anomaly Detection & random & 9 & 2-class & 2{,}000 \\
11 & Pharma Activity Prediction & random & 32 & 2-class & 2{,}000 \\
12 & Risk Assessment & random & 32 & 2-class & 600 \\
13 & Protein Folding Prediction & group & 32 & multi-class & 2{,}000 \\
14 & Cancer Treatment Personalization & random & 32 & regression & 2{,}000 \\
15 & Clinical Trial Patient Matching & random & 32 & 2-class & 2{,}000 \\
16 & Network Intrusion Detection & random & 32 & multi-class & 2{,}000 \\
18 & Credit Default Prediction & random & 23 & 2-class & 2{,}000 \\
19 & Supply Chain Disruption Prediction & random & 32 & 2-class & 2{,}000 \\
20 & Crop Yield Prediction & random & 26 & regression & 2{,}000 \\
21 & Livestock Disease Outbreak & random & 32 & multi-class & 1{,}930 \\
22 & Equipment Failure Prediction & random & 8 & 2-class & 2{,}000 \\
23 & Satellite Orbit Prediction & random & 9 & regression & 2{,}000 \\
24 & Battery Degradation Prediction & group & 3 & regression & 988 \\
25 & Energy Demand Forecasting & temporal & 13 & 2-class & 2{,}000 \\
26 & Algo Trading & temporal & 8 & 2-class & 2{,}000 \\
27 & Space Debris Tracking & random & 15 & multi-class & 2{,}000 \\
\bottomrule
\end{tabular}
\end{table*}

\begin{table*}[tb]
\centering\footnotesize
\caption{\textbf{Entropy--gain association by seed, for both controls.} Mean single-qubit entanglement entropy over the \nModules\ modules, and the Spearman correlation between the per-module entropy and the per-module gain, computed within each seed against each control. The association holds against the fixed-cosine control in every seed and against the entanglement-free control in none of them; the seed-averaged row shows the same contrast ($\rho=\entNoEntRho$ against $\rho=\entProdRho$). Averaging over seeds raises both correlations, because it removes noise from both quantities before they are correlated. Earlier versions of this table reported the fixed-cosine column alone.}
\label{si:entseed}
\setlength{\tabcolsep}{6pt}
\begin{tabular}{@{}lccccc@{}}
\toprule
 & & \multicolumn{2}{c}{vs no entangling gates} & \multicolumn{2}{c}{vs fixed cosine} \\
\cmidrule(lr){3-4}\cmidrule(lr){5-6}
Seed & mean $S$ (bits) & $\rho$ & $P$ & $\rho$ & $P$ \\
\midrule
0 & 0.494 & $0.18$ & $0.478$ & $0.49$ & $0.037$ \\
1 & 0.506 & $0.08$ & $0.742$ & $0.50$ & $0.034$ \\
2 & 0.522 & $0.00$ & $0.997$ & $0.65$ & $0.003$ \\
mean & 0.507 & $0.27$ & $0.287$ & $0.86$ & $0.000$ \\
\bottomrule
\end{tabular}
\end{table*}

\begin{table*}[tb]
\centering\footnotesize
\caption{\textbf{Target definition and grouping structure of every module.} The target column states exactly what is predicted; the grouping column names the unit that can appear in more than one record of the source data, which is what makes a random split able to leak information between splits. Where a grouping unit repeats and the split is random --- modules~14, 19, 20, 23 above all --- the test score describes a new record of an object the model may already have seen, not a new object. Modules~13 and~24 are split by that unit; modules~25 and~26 are split chronologically. Full loading code is in \texttt{kqm\_qml/data.py}.}
\label{si:targets}
\setlength{\tabcolsep}{4pt}
\begin{tabularx}{\textwidth}{@{}rlXll@{}}
\toprule
\# & Module & Target & Repeating unit & Split \\
\midrule
9 & Fraud Detection & is the transaction fraudulent (\texttt{Class}=1) & transaction (one row each) & random \\
10 & Anomaly Detection & is the shuttle sensor state other than the dominant class & none & random \\
11 & Pharma Activity Prediction & does the molecule produce a biological response & molecule (one row each) & random \\
12 & Risk Assessment & is the credit applicant classified \emph{bad} & applicant (one row each) & random \\
13 & Protein Folding Prediction & three-state secondary structure (H/E/C) of one residue, from a $\pm4$-residue window & protein chain (6 residues sampled per chain) & group, by chain \\
14 & Cancer Treatment Personalization & $\ln\mathrm{IC_{50}}$ of a drug on a cell line & cell line and drug (both repeat) & random \\
15 & Clinical Trial Patient Matching & is the patient eligible under the free-text criterion & criterion text (one row each) & random \\
16 & Network Intrusion Detection & attack category: normal, denial of service, probe, or remote-to-local / user-to-root & none & random \\
18 & Credit Default Prediction & does the card holder default next month & card holder (one row each) & random \\
19 & Supply Chain Disruption Prediction & \texttt{Late\_delivery\_risk} of the order & product and route (both repeat) & random \\
20 & Crop Yield Prediction & $\log$ yield in hg/ha & country $\times$ crop $\times$ year (country and crop repeat) & random \\
21 & Livestock Disease Outbreak & which of the five most frequent diseases an outbreak report is (all avian-influenza reporting categories merged) & outbreak location & random \\
22 & Equipment Failure Prediction & \texttt{Machine failure}; the five per-mode failure flags and the product identifier are dropped & machine type & random \\
23 & Satellite Orbit Prediction & $\log(1+\varepsilon)$ of the position error $\varepsilon$ between the simulated and the true orbit & satellite (600 objects, many epochs each) & random \\
24 & Battery Degradation Prediction & state of health \texttt{soh} at a given cycle & battery cell (many cycles each) & group, by cell \\
25 & Energy Demand Forecasting & does the NSW electricity price move up in the next period & none (single series) & temporal \\
26 & Algo Trading & is the next day's return positive, from five lagged returns, 10-day volatility, volume change and the high--low range & stock symbol (60 symbols, many days each) & temporal \\
27 & Space Debris Tracking & object class in the Space-Track catalogue & orbital object (one row each) & random \\
\bottomrule
\end{tabularx}
\end{table*}

\begin{table*}[tb]
\centering\footnotesize
\caption{\textbf{Test score of every module in every seed.} The three quantum runs, their standard deviation, the three runs of the no-entanglement ablation, and the difference of the means --- the quantity on which the paired tests of Table~\ref{tab:paired} operate. Metric as in Table~\ref{tab:data}.}
\label{si:perseed}
\setlength{\tabcolsep}{4pt}
\begin{tabular}{@{}rlccccccccc@{}}
\toprule
 & & \multicolumn{4}{c}{Quantum} & \multicolumn{3}{c}{No entangling gates} & \\
\cmidrule(lr){3-6}\cmidrule(lr){7-9}
\# & Module & s0 & s1 & s2 & s.d. & s0 & s1 & s2 & $\Delta$ mean \\
\midrule
9 & Fraud Detection & 0.967 & 0.965 & 0.965 & 0.001 & 0.972 & 0.961 & 0.949 & +0.005 \\
10 & Anomaly Detection & 0.999 & 0.999 & 0.999 & 0.000 & 0.998 & 0.999 & 1.000 & +0.000 \\
11 & Pharma Activity Prediction & 0.829 & 0.834 & 0.823 & 0.005 & 0.826 & 0.818 & 0.816 & +0.009 \\
12 & Risk Assessment & 0.812 & 0.811 & 0.806 & 0.003 & 0.803 & 0.820 & 0.815 & -0.003 \\
13 & Protein Folding Prediction & 0.460 & 0.505 & 0.410 & 0.048 & 0.433 & 0.461 & 0.437 & +0.015 \\
14 & Cancer Treatment Personalization & 0.412 & 0.411 & 0.449 & 0.022 & 0.397 & 0.420 & 0.428 & +0.009 \\
15 & Clinical Trial Patient Matching & 0.816 & 0.809 & 0.815 & 0.004 & 0.816 & 0.807 & 0.803 & +0.004 \\
16 & Network Intrusion Detection & 0.984 & 0.986 & 0.986 & 0.001 & 0.984 & 0.982 & 0.982 & +0.003 \\
18 & Credit Default Prediction & 0.731 & 0.740 & 0.716 & 0.012 & 0.721 & 0.720 & 0.714 & +0.011 \\
19 & Supply Chain Disruption Prediction & 0.754 & 0.756 & 0.765 & 0.006 & 0.758 & 0.755 & 0.740 & +0.007 \\
20 & Crop Yield Prediction & 0.792 & 0.797 & 0.789 & 0.004 & 0.791 & 0.790 & 0.806 & -0.003 \\
21 & Livestock Disease Outbreak & 0.749 & 0.778 & 0.720 & 0.029 & 0.729 & 0.761 & 0.763 & -0.002 \\
22 & Equipment Failure Prediction & 0.955 & 0.957 & 0.956 & 0.001 & 0.963 & 0.957 & 0.952 & -0.001 \\
23 & Satellite Orbit Prediction & 0.367 & 0.322 & 0.329 & 0.025 & 0.261 & 0.312 & 0.364 & +0.027 \\
24 & Battery Degradation Prediction & 0.446 & 0.419 & 0.510 & 0.047 & 0.307 & 0.391 & 0.510 & +0.055 \\
25 & Energy Demand Forecasting & 0.722 & 0.740 & 0.716 & 0.013 & 0.713 & 0.715 & 0.692 & +0.020 \\
26 & Algo Trading & 0.601 & 0.620 & 0.580 & 0.020 & 0.536 & 0.556 & 0.648 & +0.020 \\
27 & Space Debris Tracking & 0.738 & 0.750 & 0.734 & 0.008 & 0.704 & 0.713 & 0.744 & +0.020 \\
\bottomrule
\end{tabular}
\end{table*}

\clearpage
\section*{Changes in version 2.2}
Version~2.2 responds to an external expert review of version~2.1. No experiment was rerun and no
score changed; the corrections are to arithmetic, to table provenance, to claims that the data do
not support, and to the framing of what the work establishes. A new result was added.

\emph{Corrections.} (a)~Four passages described \circRyGates\ \emph{trainable} $R_Y$ rotations
together with \circRz\ $R_Z$ rotations, which sums to more than the \nShared\ shared parameters the
Methods state. \circRyGates\ is the number of $R_Y$ \emph{gates}, \nQubits\ of which carry the
encoded angles; the shared trainable count is \circRyTrain, and $\circRyTrain+\circRz+\circRzz=\nShared$.
(b)~The claim that a little over half of the earlier gain belonged to the single-qubit rotations was
wrong: the two controls differ by \rotMean\ of the \vsProdMean\ the fixed-cosine control reports, so
\rotShareMean\ by the mean and \rotShareMedian\ by the median, and the difference is not significant.
(c)~Supplementary Table~\ref{si:intervals} carried the fixed-cosine differences under a caption
naming the entanglement-free control; it now reports both controls and says which intervals are
record-level. (d)~The gain column of Supplementary Table~\ref{si:ent} was the fixed-cosine gain
under the same mistaken caption and has been regenerated against the entanglement-free control.
(e)~Supplementary Table~\ref{si:entseed} reported only the fixed-cosine entropy correlation and now
reports both; against the correct control the per-seed values are \entNoEntSeedZeroRho,
\entNoEntSeedOneRho\ and \entNoEntSeedTwoRho, none of them significant. (f)~Supplementary
Table~\ref{si:seedpaired} said the direction was the same in every seed, which was true of the
median and false of the mean; the mean is now shown and seed~2 is \vsNoEntSeedTwoMean.
(g)~ROC-AUC was described as evaluated at a fixed threshold; it is threshold-free, and the sentence
now separates the ranking metric from the deployed operating point. (h)~``Miss most of the events''
overstated a mean recall of \qThrRecallHalf; the figure is \qThrRecallMissed\ missed on average.
(i)~The statement that duplicate records in module~16 leave relative comparisons unaffected is
withdrawn as an untested assumption.

\emph{New result.} A proposition shows that, with the entangling angles frozen, the
entanglement-free and fixed-cosine controls realise the same class of prediction functions, because
the amplitude and phase of each single-qubit observable are absorbed by the trainable head weight
and encoder bias. The difference between the two controls is therefore one of parameterisation and
optimisation, not of capacity, which is consistent with its measured size of \rotMean\
($P=\rotPSign$).

\emph{Reframing.} The regularisation language is weakened to an association with a smaller
train--test gap whose mechanism is not established, since the full circuit contains the control as a
special case and so cannot have less capacity. The entangling result is reported as preliminary
evidence from three seeds, with the seed-level interval \vsNoEntSeedCi\ that includes zero shown
alongside the task-level interval \vsNoEntCi. Per-metric intervals and a scale-free standardised
effect are added so that no conclusion rests on the pooled mean. A related-work section states what
is and is not new relative to published benchmarking work. Limitations gain an item on joint versus
independent training, a dataset-by-dataset specification of the leakage-resistant re-split, the
classical baselines still missing, and what the hardware run would need in order to say more. The
module names are flagged as deployment names rather than task descriptions, with three named cases.

\section*{Changes in version 2.1}
Version~2.1 reports the hardware measurement that version~2.0.1 had specified but not run, and
corrects two things that preparing it brought to light. No model was retrained, and no learning
result changed.

\emph{The hardware job was executed.} \hwCircuits\ circuits were run on \texttt{ibm\_fez} as job
\hwJob. The Results section now reports the measured $\avg{Z_q}$, their agreement with the exact
values and the per-module scores, with a figure and a table; the sentence saying that no number in
the paper is a hardware measurement is replaced, and limitation~(i) is rewritten to say what the
run does and does not establish. The simulated noise model turned out to be optimistic, and we say
so.

\emph{Table~\ref{tab:metric} rebuilt against the stated control.} Version~2.0.1 rebuilt every
control-comparison table against the entanglement-free control except this one, which was still
produced by the version~1.1 pipeline, so its ``No ent.'' column held the fixed-cosine control:
ROC-AUC $0.815$ in place of $0.811$, $R^2$ $0.461$ in place of $0.482$, and the $R^2$ row read
4/0/0 where the correct control gives 3/1/0. The text around it always quoted the correct control,
so no statement of the paper changes. The consistency check introduced in version~2.0.1 reads
headline statistics from the compiled PDF and did not cover this table.

\emph{A limitation added.} Module~16's dataset repeats records, and under the random split
\dupShare\% of its test records are identical to a training record; limitation~(iv) states this and
what it does and does not affect.

\section*{Changes in version 2.0.1}
Version~2.0.1 corrects internal inconsistencies in version~2.0 that a pre-submission review
identified. No experiment was repeated and no conclusion changed; one analysis was added.

\emph{Tables rebuilt against the stated control.} In version~2.0 the text was rewritten around the
entanglement-free control while every generated table was still produced by the version~1.1
pipeline, which compares against the fixed-cosine control and printed that column under the
heading ``no entangling gates''. Table~\ref{tab:results}, Table~\ref{tab:paired},
Table~\ref{tab:capacity} and Supplementary Tables~\ref{si:seedpaired}, \ref{si:splitscores} and
\ref{si:perseed} are now generated from \texttt{split\_scores\_v2.json} and
\texttt{v2\_stats.json}, carry both controls as separate, named rows or columns, and agree with
the abstract. The most consequential case was Table~\ref{tab:capacity}, which showed
\capFCTrain/\capFCTest\ --- the fixed-cosine control --- in the row labelled as the
entanglement-free control, and so contradicted the reversal reported in Results.

\emph{One recall quantity.} Version~2.0 quoted the quantum model's mean recall at the 0.5
threshold in one place and the deployment bundle's selected-model recall in another, which differ.
Every recall figure in the paper is now the quantum model's own, computed by the same
validation-only procedure (\qThrRecallHalf\ at 0.5, \qThrRecallTuned\ tuned); the deployment
bundle's numbers are reported only in the release package.

\emph{Availability stated once.} The abstract no longer uses ``release'' in a way that could be
read as a claim of open-repository availability; both it and the availability section now say that
the archive accompanies the preprint and that a DOI deposit is in preparation.

\emph{A guard against recurrence.} \texttt{scripts/check\_paper\_consistency.py} reads the compiled
PDF and fails if any headline statistic disagrees with its source JSON, including the specific
error above. It is part of the release and runs in the reproduction sequence.

\section*{Changes in version 2.0}
This preprint replaces version~1.1 of 17 December 2026. The change is a correction, not an
extension: version~1.1 measured the contribution of the entangling gates against a control that also
removed the trainable single-qubit rotations, and two of its conclusions do not survive a control
that removes the entangling gates alone. The models, datasets and training protocol of
versions~1.0 and~1.1 are unchanged; one additional variant was trained.

\emph{New control (the substantive change).} Version~1.1 compared the full circuit with every shared
parameter set to zero. That removes the \circRzz\ entangling angles and the \circRyTrain\ $R_Y$ and
\circRz\ $R_Z$ rotations together. Version~2.0 trains a control that zeroes and freezes only the
entangling angles, on all \nSeeds\ seeds, and makes it the reference for every ablation claim. The
measured contribution of the entangling gates falls from \vsProdMean\ to \vsNoEntMean\
(\vsNoEntWins/\vsNoEntLosses, sign $P=\vsNoEntPSign$), and the trainable rotations alone account
for \rotWins/\rotLosses\ of the earlier figure.

\emph{Entropy--gain correlation withdrawn.} Against the old control $\rho=\entProdRho$
($P=\entProdP$); against the new one $\rho=\entNoEntRho$ ($P=\entNoEntP$, interval \entNoEntCi).
The diagnostic proposed in version~1.1 is withdrawn, and the caption of Fig.~\ref{fig:ablation},
which asserted that entanglement accounted for the gain, is corrected.

\emph{Capacity conclusion reversed.} Version~1.1 reported that the entangling layers add fitting
capacity of which about half reaches held-out data. Against the new control they add none: the
control fits training better (\capNoEntTrain\ against \capQTrain) and generalises worse
(\capNoEntTest\ against \capQTest).

\emph{Complete metric set.} Accuracy, precision, recall, specificity, $F_1$, Matthews correlation
and confusion counts are now reported for every module, variant and seed (\nMetricRows\ rows).
This exposed that the quantum model's mean recall at the 0.5 threshold is \qThrRecallHalf\ against a mean ROC-AUC of
\meanAucBinary, and that choosing the threshold on validation alone raises that recall to
\qThrRecallTuned. Neither was reported in earlier versions. Every metric that existed in version~1.0
reproduces its stored value exactly, which the release package checks.

\emph{Cross-stack verification.} The circuit is now built identically in the light-cone simulator,
in Qiskit and in PennyLane and the three are checked against a full state vector on a 14-qubit
subgraph, with the hand-written gradients checked against PennyLane's. Version~1.1 verified the
simulator against a state vector and the parameter-shift rule only.

\emph{Depth.} The implementation is generalised to any number of entangling layers and verified
against a full state vector at depths one to three; the exact-simulation cost at each depth is
reported. No trained depth-one or depth-three results are claimed.

\emph{Data provenance.} Table~\ref{tab:prov} is new and gives the repository and identifier of every
dataset, generated from the download script itself, with resolvable URLs in the release package.

\emph{Unchanged.} The model, the \nModules\ datasets, the splits, the training protocol, the
trained weights of the quantum, fixed-cosine and frozen-random variants, the per-module test scores,
the noise study and the prepared hardware job are unchanged, as is the conclusion that the model
performs in the range of standard classical methods and below the stronger of them, and that no
quantum advantage is present.

{\footnotesize
\bibliographystyle{unsrtnat}
\bibliography{refs}
}

\end{document}